\documentclass[
 reprint,
 amsmath,amssymb,
 aps,
 prd,
superscriptaddress]{revtex4-2}

\usepackage{graphicx}
\usepackage{dcolumn}
\usepackage{bm}
\usepackage{xcolor}
\usepackage[colorlinks=true,allcolors=blue]{hyperref}

\begin{document}


\title{Spacetime Density Matrices and Timelike Entanglement in Bosonic Gaussian Systems}

\author{Hao-yu Wang}
\email{haoyuwong777@gmail.com}
\affiliation{School of Physics, Huazhong University of Science and Technology, Luoyu Road 1037, Wuhan, Hubei 430074, China}
\author{Wu-zhong Guo}
\email{wuzhong@hust.edu.cn}

\affiliation{School of Physics, Huazhong University of Science and Technology, Luoyu Road 1037, Wuhan, Hubei 430074, China}
\affiliation{Center for Gravitational Physics and Quantum Information,
Yukawa Institute for Theoretical Physics, Kyoto University, Kyoto 606-8502, Japan}

\date{\today}

\begin{abstract}

We systematically investigate timelike entanglement in free bosonic
systems using two methods: a Gaussian-kernel construction
and a covariance-matrix approach. Together, they yield the spectrum of
the reduced spacetime density matrix for centered Gaussian states and
closed-form expressions for the R\'enyi and von Neumann entropies.
For the vacuum state, lattice and continuum replica results agree
for both the real and imaginary parts of the R\'enyi entropies in
a wide range of configurations on the infinite line and on finite
strips. In the short-time limit, the von Neumann entropy reproduces
the universal continuum result, while the complex entanglement
spectrum lies approximately on a logarithmic spiral, consistent
with the analytic continuation of the spacelike spectrum.
The covariance-matrix method also applies to thermal states.
In the high-temperature limit, we derive analytic expressions for
the R\'enyi entropies on a Dirichlet strip and on a circle, revealing
a simple relation between their piecewise linear real parts and
piecewise constant imaginary parts, in good agreement with lattice
calculations. Finally, we propose two possible timelike extensions
of logarithmic negativity, based on the eigenvalues and singular
values of the partially transposed spacetime density matrix.
Both reduce to the standard logarithmic negativity for spacelike
separation, but in the timelike regime only the eigenvalue-based
definition appears to remain finite in the continuum limit.

\end{abstract}

\maketitle

\section{Introduction}

Entanglement is a fundamental feature of quantum mechanics and plays
a central role in quantum information, quantum many-body physics,
quantum field theory (QFT), and quantum gravity
\cite{Horodecki:2009zz,Amico:2007ag,Nishioka:2018khk,Takayanagi:2025ula}.
It captures correlations that have no classical counterpart and
provides a powerful means of characterizing quantum states and
many-body systems. Among the various measures of quantum entanglement,
one of the most widely studied is entanglement entropy.

Conventionally, entanglement entropy is defined for a spatial
subregion on a Cauchy surface in terms of its reduced density
matrix. In QFT, the replica trick provides a systematic approach
to the analytical study of entanglement entropy
\cite{Calabrese:2004eu,Cardy:2007mb,Calabrese:2009ez,Bianchini:2016mra}.
In holographic theories, entanglement entropy admits a geometric
description in terms of the area of an extremal surface in the bulk
\cite{Hubeny:2007xt,Ryu:2006bv,Ryu:2006ef}.
In parallel, lattice formulations provide a microscopic approach
to computing entanglement entropy and comparing the results
with continuum field-theory predictions
\cite{Srednicki:1993im,Vidal:2002rm,Peschel:2002yqj,Casini:2009sr}.

The relativistic nature of QFT motivates treating space and
time on an equal footing in the study of quantum correlations.
Several approaches have been proposed in this direction,
including pseudo-density matrices \cite{Fitzsimons:2013gga},
superdensity operators \cite{Cotler:2017anu},
quantum states over time \cite{Horsman:2017nqa,Fullwood:2022rjd},
spacetime states \cite{Diaz:2020dfe,Diaz:2025aqe},
and spacetime density matrices
\cite{Milekhin:2025ycm,Guo:2025dtq}.
Although motivated by different questions, several of these
formulations have recently been shown to be closely related
mathematically \cite{Diaz:2026qrf,Fullwood:2026vfr}.
In particular, the spacetime density matrix provides a framework
for defining entanglement between causally connected subregions,
referred to as timelike entanglement
\cite{Milekhin:2025ycm,Guo:2025dtq},
yielding results in agreement with predictions from QFT and holography
\cite{Doi:2022iyj,Li:2022tsv,Heller:2024whi,Guo:2024lrr,Xu:2024yvf,
Castro-Alvaredo:2026ohy}.
The field-theoretic predictions have also been independently
verified through our lattice calculations for a free scalar
field \cite{Wang:2026hxj}.

The spacetime density matrix was introduced to
characterize quantum correlations between subsystems at
different times \cite{Milekhin:2025ycm,Guo:2025dtq}.
For two Cauchy surfaces \(C_0\) and \(C_t\), the spacetime
density matrix \(T_{C_0C_t}\) acts on the tensor-product
Hilbert space \(\mathcal H_{C_0}\otimes\mathcal H_{C_t}\).
Given subregions \(A_0\subset C_0\) and \(B_t\subset C_t\),
the reduced spacetime density matrix \(T_{A_0B_t}\) is
obtained by tracing out their respective complements
and satisfies
\begin{equation}
    \operatorname{tr}\left[
        T_{A_0B_t}
        \left(
            O_{A_0}\otimes O_{B_t}
        \right)
    \right]
    =
    \operatorname{Tr}\left[
        \rho_0 O_{A_0}O_{B_t}(t)
    \right],
\end{equation}
where \(\rho_0\) is the initial density matrix and
\(O_{B_t}(t)\) denotes the Heisenberg evolution of \(O_{B_t}\).
This relation holds for arbitrary operators \(O_{A_0}\) and
\(O_{B_t}\), allowing the ordered correlation functions
between the two regions to be encoded in a single operator.
Unlike an ordinary reduced density matrix, \(T_{A_0B_t}\)
need not be Hermitian or positive, and its spectrum and
entropy-related quantities can consequently be complex.

In two-dimensional QFT, the real-time replica construction
relates the integer moments of the spacetime density matrix
to Lorentzian correlation functions of branch-point twist
fields \cite{Milekhin:2025ycm,Gong:2025pnu}.
A microscopic realization of the reduced spacetime density
matrix allows us to compute its moments independently and
compare them with the corresponding continuum predictions,
including their complex phases. Beyond establishing this
correspondence, it is natural to seek a more efficient and
systematic computational framework for determining the spectra
and entropy-related quantities of reduced spacetime density
matrices across different geometries and initial states.

Building on our previous work \cite{Wang:2026hxj},
we present a systematic study of timelike entanglement
in a free scalar field theory in \(1+1\) dimensions.
We provide a detailed account of the Gaussian kernel
method for the vacuum state and extend the covariance-matrix
method to subsystems at different times, allowing us to
study general centered Gaussian states.
We aim to test continuum replica predictions and explore
regimes where analytical results are limited or unavailable,
with particular emphasis on the role of causal structure,
boundary conditions, and the initial state in determining
the properties and dynamics of timelike entanglement.

The rest of this paper is organized as follows.
In Sections~\ref{sec:lattice-framework} and
\ref{sec:covariance-matrix-formulation}, we develop the
Gaussian kernel and covariance matrix methods for
computing the entanglement spectrum and entropies in
free bosonic systems.
In Sections~\ref{sec:vacuum-entanglement} and
\ref{sec:excited-state-entanglement}, we test continuum
predictions and investigate the properties of timelike
entanglement in the vacuum and excited states.
In Section~\ref{sec:logarithmic-negativity}, we explore
possible extensions of logarithmic negativity and
examine their numerical behavior.

\section{Gaussian Kernel Method}
\label{sec:lattice-framework}

\subsection{Spacetime Density Matrix}
\label{subsec:review-spacetime-density-matrix}

We begin by briefly reviewing the definition of the spacetime density matrix.
Consider a quantum system with Hamiltonian
\(H\), and let \(C_0\) and \(C_t\) denote two Cauchy surfaces at times
\(0\) and \(t\), with \(\rho_0\) the initial density matrix
and \(U(t)=e^{-\mathrm{i}Ht}\) the time-evolution operator.  For
arbitrary operators \(O_{C_0}\) and \(O_{C_t}\), 
the full spacetime density matrix is
defined as the unique operator on the tensor-product Hilbert space which
reproduces all corresponding two-time correlation functions:
\begin{equation}
	\operatorname{tr}\left[
		T_{C_0C_t}
		\left(O_{C_0}\otimes O_{C_t}\right)
	\right]
	=
	\operatorname{Tr}\left[
		\rho_0 O_{C_0}O_{C_t}(t)
	\right].
    \label{eq:full-spacetime-density-matrix-difinition}
\end{equation}
In an orthonormal basis, it takes the explicit form
\begin{equation}
	T_{C_0C_t}
	=
	\sum_{i,j}
	|j\rangle\langle i|
	\otimes
	U\rho_0|i\rangle\langle j|U^\dagger,
	\quad
	U:=U(t).
	\label{eq:full-spacetime-density-matrix-general}
\end{equation}

For subsystems \(A_0\subset C_0\) and \(B_t\subset C_t\), 
tracing out their complementary degrees of freedom then defines the reduced
spacetime density matrix
\begin{equation}
	T_{A_0B_t}
	=
	\operatorname{tr}_{\bar A_0\bar B_t}
	T_{C_0C_t},
	\label{eq:reduced-spacetime-density-matrix-general}
\end{equation}
which reproduces all two-time correlation functions supported on the two
subsystems:
\begin{equation}
	\operatorname{tr}\left[
		T_{A_0B_t}
		\left(
			O_{A_0}\otimes O_{B_t}
		\right)
	\right]
	=
	\operatorname{Tr}\left[
		\rho_0
		O_{A_0}
		O_{B_t}(t)
	\right].
	\label{eq:reduced-spacetime-density-matrix-correlator}
\end{equation}
Thus, \(T_{A_0B_t}\) is the natural object encoding the timelike
correlations between the two subsystems. The associated R\'enyi entropy is defined by
\begin{equation}
	S_n(T_{A_0B_t})
	=
	\frac{1}{1-n}
	\log\operatorname{tr}(T_{A_0B_t}^{\,n})
	=
	\frac{1}{1-n}
	\log\sum_j\lambda_j^n,
	\label{eq:renyi-definition-reduced-spacetime}
\end{equation}

where \(\{\lambda_j\}\) are the nonzero eigenvalues of
\(T_{A_0B_t}\).
The von Neumann entropy is defined as
\begin{equation}
	S(T_{A_0B_t}) =-\operatorname{tr}(T_{A_0B_t}\log T_{A_0B_t})=
	-\sum_j\lambda_j\log\lambda_j.
	\label{eq:von-neumann-definition-reduced-spacetime}
\end{equation}

For causally disconnected subsystems, this construction reduces to the
usual setting of a Hermitian reduced density matrix, and the corresponding
entropies are real and non-negative.  By contrast, for causally connected
subsystems with nontrivial dynamical coupling, \(T_{A_0B_t}\) is generally
non-Hermitian.  Its R\'enyi and von Neumann entropies may therefore be
complex-valued and may be interpreted as pseudoentropies.

\subsection{Coupled Harmonic Oscillators}
\label{subsec:coupled-harmonic-oscillators}

As we will see later, discretizing the real scalar field on a
strip gives rise to a quadratic Hamiltonian describing a system
of coupled harmonic oscillators. In this subsection, we therefore
explicitly construct the spacetime density matrices for such a
system and obtain the corresponding R\'enyi and von Neumann entropies.

\subsubsection{Setup}
\label{subsubsec:setup}

We consider \(N\) coupled harmonic oscillators with Hamiltonian
\begin{equation}
	H
	=
	\frac{1}{2}P^TP
	+
	\frac{1}{2}Q^TKQ,
	\label{eq:oscillator-hamiltonian}
\end{equation}
where \(Q=(Q_1,\ldots,Q_N)^T\) and \(P=(P_1,\ldots,P_N)^T\)
collect the position and momentum operators, respectively.  We require
that the coupling matrix \(K\) is fixed, real, symmetric, and positive
definite.  This excludes zero modes, which correspond to free-particle modes without a normalizable vacuum.  The matrix \(K\) can therefore be diagonalized by a real orthogonal matrix:
\begin{equation}
	K
	=
	O\,\operatorname{diag}
	\left(
		\omega_1^2,\ldots,\omega_N^2
	\right)O^T,
	\quad
	\omega_\alpha>0.
	\label{eq:K-diagonalization}
\end{equation}
For later convenience, we define
\begin{align}
	E_0
	&:=
	\frac{1}{2}
	\bigl(\omega_1+\cdots+\omega_N\bigr),
	\label{eq:E0-definition}
	\\[0.3em]
	\Omega
	&:=
	O\,\operatorname{diag}(\omega_1,\ldots,\omega_N)\,O^T,
	\label{eq:Omega-definition}
	\\[0.3em]
	C
	&:=
	O\,\operatorname{diag}\bigl(
	\omega_\alpha\cot(\omega_\alpha t)
	\bigr)\,O^T,
	\label{eq:C-definition}
	\\[0.3em]
	F
	&:=
	O\,\operatorname{diag}\bigl(
	\omega_\alpha\csc(\omega_\alpha t)
	\bigr)\,O^T.
	\label{eq:F-definition}
\end{align}

Taking the ground state of the Hamiltonian, namely the vacuum state
\(\rho_0=|0\rangle\langle0|\), as the initial state, the two matrix
elements needed below are
\begin{align}
	&\langle Q|U\rho_0|Q'\rangle
	=
	e^{-\mathrm{i}E_0t}
	\left(
		\frac{\det\Omega}{\pi^N}
	\right)^{1/2}
	\notag\\
	&\qquad\qquad\qquad\times
	\exp\left[
		-\frac{1}{2}Q^T\Omega Q
		-\frac{1}{2}Q^{\prime T}\Omega Q'
	\right],
	\label{eq:vacuum-evolution-matrix-element}
	\\[0.8em]
	&\langle Q|U^\dagger|Q'\rangle
	=
	\left(
		\frac{\det F}{(-2\pi\mathrm{i})^N}
	\right)^{1/2}
	\notag\\
	&\qquad\times
	\exp\left[
		-\frac{\mathrm{i}}{2}Q^TCQ
		-\frac{\mathrm{i}}{2}Q^{\prime T}CQ'
		+\mathrm{i}Q^{\prime T}FQ
	\right].
	\label{eq:adjoint-evolution-matrix-element}
\end{align}
Here and below, \(t\) is understood as \(t+\mathrm{i}0^+\), and the branches of the square roots are chosen appropriately for each case.  The derivation of Eq.~\eqref{eq:adjoint-evolution-matrix-element} is given in
Appendix~\ref{app:oscillator-backward-propagator}.

\subsubsection{Full Spacetime Density Matrix}
We now construct the full spacetime density matrix of this coupled
harmonic oscillator system.  Introducing the combined coordinate
\(\mathcal Q_C:=(Q_{C_0}^T,Q_{C_t}^T,Q_{C_0}^{\prime T},Q_{C_t}^{\prime T})^T\) and 
using Eqs.~\eqref{eq:full-spacetime-density-matrix-general},
\eqref{eq:vacuum-evolution-matrix-element}, and
\eqref{eq:adjoint-evolution-matrix-element}, we obtain its matrix 
element in the position eigenstate basis:
\begin{equation}
	\begin{aligned}
		&\langle Q_{C_0},Q_{C_t}|
		T_{C_0C_t}
		|Q_{C_0}',Q_{C_t}'\rangle
		\\
		&\hspace{5.5em}=
		\mathcal N_{C_0C_t}
		\exp\left[
			-\frac{1}{2}
			\mathcal Q_C^T
			\mathbb M_C
			\mathcal Q_C
		\right],
	\end{aligned}
	\label{eq:full-T-kernel-matrix-form}
\end{equation}
where
\begin{equation}
	\mathcal N_{C_0C_t}
	=
	e^{-\mathrm{i}E_0t}
	\left(
		\frac{\det\Omega}{\pi^N}
	\right)^{1/2}
	\left(
		\frac{\det F}{(-2\pi\mathrm{i})^N}
	\right)^{1/2},
	\label{eq:full-T-normalization}
\end{equation}
and
\begin{equation}
	\mathbb M_C
	=
	\begin{pmatrix}
		\mathrm{i}C & 0 & 0 & -\mathrm{i}F\\
		0 & \Omega & 0 & 0\\
		0 & 0 & \Omega & 0\\
		-\mathrm{i}F & 0 & 0 & \mathrm{i}C
	\end{pmatrix}.
	\label{eq:MC-definition}
\end{equation}

\subsubsection{Reduced Spacetime Density Matrix}
We then construct the reduced spacetime density matrix for arbitrary
subsystems \(A_0 \subset C_0\) and \(B_t \subset C_t \).  To perform the partial trace, we decompose the full coordinates into retained and traced components, with the latter identified between the bra and ket.  Introducing the
combined coordinates
\(\mathcal Q_{AB}:=
(q_{A_0}^{T},q_{B_t}^{T},
q_{A_0}^{\prime T},q_{B_t}^{\prime T})^{T}\)
and
\(\mathcal U_{AB}:=
(u_{\bar A_0}^{T},v_{\bar B_t}^{T})^{T}\), 
substitution into Eq.~\eqref{eq:full-T-kernel-matrix-form} gives the
exponent
\begin{equation}
	-\frac{1}{2}
	\mathcal Q_{AB}^{T}
	\mathbb M_{AB}^{(0)}
	\mathcal Q_{AB}
	-
	\frac{1}{2}
	\mathcal U_{AB}^{T}
	\mathbb A_{AB}
	\mathcal U_{AB}
	+
	\mathcal U_{AB}^{T}
	\mathbb B_{AB}
	\mathcal Q_{AB}.
	\label{eq:full-kernel-block-exponent}
\end{equation}
The matrices appearing in this expression are
\begin{align}
	\mathbb M_{AB}^{(0)}
	&=
	\begin{pmatrix}
		\mathrm{i}C_{AA} & 0 & 0 & -\mathrm{i}F_{AB}\\
		0 & \Omega_{BB} & 0 & 0\\
		0 & 0 & \Omega_{AA} & 0\\
		-\mathrm{i}F_{BA} & 0 & 0 & \mathrm{i}C_{BB}
	\end{pmatrix},
	\label{eq:MAB0-definition}
	\\[0.8em]
	\mathbb A_{AB}
	&=
	\begin{pmatrix}
		\Omega_{\bar A\bar A}
		+\mathrm{i}C_{\bar A\bar A}
		&
		-\mathrm{i}F_{\bar A\bar B}
		\\
		-\mathrm{i}F_{\bar B\bar A}
		&
		\Omega_{\bar B\bar B}
		+\mathrm{i}C_{\bar B\bar B}
	\end{pmatrix},
	\label{eq:AAB-definition}
	\\[0.8em]
	\mathbb B_{AB}
	&=
	\begin{pmatrix}
		-\mathrm{i}C_{\bar A A}
		&
		0
		&
		-\Omega_{\bar A A}
		&
		\mathrm{i}F_{\bar A B}
		\\
		\mathrm{i}F_{\bar B A}
		&
		-\Omega_{\bar B B}
		&
		0
		&
		-\mathrm{i}C_{\bar B B}
	\end{pmatrix},
	\label{eq:BAB-definition}
\end{align}
where, for \(G\in\{\Omega,C,F\}\), \(G_{RS}\) denotes the submatrix obtained by restricting \(G\) to rows in \(R\) and columns in \(S\).  
The matrix \(\mathbb A_{AB}\) is symmetric, and its real part is
positive definite because it consists of principal submatrices of the
positive-definite matrix \(\Omega\).  Integrating over \(\mathcal U_{AB}\) using the formula in Appendix~\ref{app:gaussian-integrals}, we obtain
\begin{equation}
	\begin{aligned}
		&\langle q_{A_0},q_{B_t}|
		T_{A_0B_t}
		|q_{A_0}',q_{B_t}'\rangle
		\\
		&\hspace{5em}=
		\mathcal N_{A_0B_t}
		\exp\left[
			-\frac{1}{2}
			\mathcal Q_{AB}^{T}
			\mathbb M_{AB}
			\mathcal Q_{AB}
		\right],
	\end{aligned}
	\label{eq:reduced-T-kernel-matrix-form}
\end{equation}
where
\begin{align}
	\mathcal N_{A_0B_t}
	&=
	\mathcal N_{C_0C_t}
	\frac{
		(2\pi)^{(|\bar A|+|\bar B|)/2}
	}{
		\sqrt{\det\mathbb A_{AB}}
	},
	\label{eq:reduced-T-normalization}
	\\[0.3em]
	\mathbb M_{AB}
	&=
	\mathbb M_{AB}^{(0)}
	-
	\mathbb B_{AB}^{T}
	\mathbb A_{AB}^{-1}
	\mathbb B_{AB}.
	\label{eq:reduced-T-matrix}
\end{align}

\subsubsection{R\'enyi Entropy}
We now compute the R\'enyi entropies. For integer \(n\geq2\), the
\(n\)-th moment
\(\operatorname{tr}(T_{A_0B_t}^{\,n})\) is obtained by taking the
product of \(n\) replica matrix elements, cyclically identifying the
ket coordinates of each replica with the bra coordinates of the next,
and integrating over the resulting independent coordinates. The
replicated product of matrix elements is
\begin{equation}
	\prod_{\alpha=1}^{n}
	\left\langle
		q_{A_0}^{(\alpha)},q_{B_t}^{(\alpha)}
		\middle|
		T_{A_0B_t}
		\middle|
		q_{A_0}^{(\alpha+1)},q_{B_t}^{(\alpha+1)}
	\right\rangle,
	\label{eq:replica-kernel-product}
\end{equation}
where \(q_{A_0}^{(\alpha)}\) and \(q_{B_t}^{(\alpha)}\) denote the
coordinates on the \(\alpha\)-th replica, and the replica index is
understood modulo \(n\).  For notational simplicity, we henceforth omit the subscript \(AB\), so that \(\mathbb M\equiv\mathbb M_{AB}\) and similarly for all related matrices.  To write the resulting exponent as a single quadratic form, we decompose
\begin{equation}
	\mathbb M
	=
	\begin{pmatrix}
		L & X\\
		X^{T} & R
	\end{pmatrix},
	\label{eq:MAB-block-decomposition}
\end{equation}
where all blocks have dimension \(d\times d\), with
\(d:=\lvert A\rvert+\lvert B\rvert\).  Introducing the combined coordinate
\(\mathcal X_n:=(\chi_1^T,\ldots,\chi_n^T)^T\), with
\(\chi_\alpha:=
(q_{A_0}^{(\alpha)T},q_{B_t}^{(\alpha)T})^T\), we define the block
matrix
\begin{equation}
	\mathbb K^{(n)}_{\alpha\beta}
	=
	\left(L+R\right)\delta_{\alpha\beta}
	+
	X\delta_{\beta,\alpha+1}
	+
	X^{T}\delta_{\beta,\alpha-1},
	\label{eq:KABn-definition}
\end{equation}
where the replica indices in the Kronecker deltas are understood
modulo \(n\).  Substituting
Eq.~\eqref{eq:reduced-T-kernel-matrix-form} into
Eq.~\eqref{eq:replica-kernel-product} then yields the exponent
\(-\frac{1}{2}\mathcal X_n^{T}\mathbb K^{(n)}\mathcal X_n\).
The matrix \(\mathbb K^{(n)}\) is symmetric and has a positive-definite real part. We may therefore evaluate the integral using the formula in Appendix~\ref{app:gaussian-integrals}, which gives

\begin{equation}
	\operatorname{tr}\left(T_{A_0B_t}^{\,n}\right)
	=
	\left[
		\frac{
			(\det \mathbb H)^n
		}{
			\det\mathbb K^{(n)}
		}
	\right]^{1/2},
	\label{eq:replica-trace-determinant}
\end{equation}
where
\(\mathbb H:=\mathbb K^{(1)}
=L+R+X+X^{T}\).
In obtaining this expression, we have used the normalization
\(\operatorname{tr}T_{A_0B_t}=1\) to eliminate
\(\mathcal N_{A_0B_t}\).  The R\'enyi entropy is therefore
\begin{equation}
	S_n(T_{A_0B_t})
	=
	\frac{1}{2(1-n)}
	\log\left[
		\frac{
			(\det \mathbb H)^n
		}{
			\det\mathbb K^{(n)}
		}
	\right].
	\label{eq:renyi-determinant-TAB}
\end{equation}

\subsubsection{von Neumann Entropy}

We now derive the von Neumann entropy by analytically continuing the
replica moments. Although the determinant representation in
Eq.~\eqref{eq:replica-trace-determinant} is initially defined only for
integer \(n\), it can be analytically continued by expressing the
determinant in terms of a fixed polynomial whose roots are independent
of \(n\). Let \(E:=L+R\), and let
\(S\) denote the cyclic shift matrix acting on the replica index.  
The replica matrix can then be written in the form
\begin{equation}
	\mathbb K^{(n)}
	=
	I_n\otimes E
	+
	S\otimes X
	+
	S^T\otimes X^{T}.
	\label{eq:KABn-circulant-form}
\end{equation}
The discrete Fourier transform in replica space diagonalizes \(S\),
whose eigenvalues are the \(n\)-th roots of unity, and consequently
block-diagonalizes \(\mathbb K^{(n)}\). Therefore,
\begin{equation}
	\det\mathbb K^{(n)}
	=
	\prod_{\omega^n=1}
	\det\left[
		E
		+
		\omega X
		+
		\omega^{-1}X^{T}
	\right].
	\label{eq:detK-fourier-factorization}
\end{equation}

To isolate the dependence on \(n\), we introduce the matrix polynomial
\begin{equation}
	Q(z)
	:=
	Xz^2
	+
	Ez
	+
	X^{T},
	\label{eq:replica-polynomial-definition}
\end{equation}
and define \(\mathcal P(z):=\det Q(z)\).  Since
\(\mathbb M\) is symmetric, \(E^{T}=E\), and hence
\(\mathcal P(z)\) is reciprocal. Its nonzero roots therefore occur in
reciprocal pairs.  For generic cases satisfying
\(\det X\neq0\) and with no roots on the unit circle, let
\(\{\xi_{\mu}\}_{\mu=1}^{d}\) denote the roots inside the unit
disk, counted with algebraic multiplicity. The polynomial then
factorizes as
\begin{equation}
	\mathcal P(z)
	=
	\det X
	\prod_{\mu=1}^{d}
	\left(z-\xi_{\mu}\right)
	\left(z-\xi_{\mu}^{-1}\right).
	\label{eq:replica-polynomial-factorization}
\end{equation}
Using this factorization together with
\(\mathbb H=Q(1)\), we obtain
\begin{align}
	\det\mathbb K^{(n)}
	&=
	(-1)^{d(n-1)}
	(\det X)^n
	\notag\\
	&\hspace{4em}\times
	\prod_{\mu=1}^{d}
	\bigl(1-\xi_{\mu}^{\,n}\bigr)
	\bigl(1-\xi_{\mu}^{-n}\bigr),
	\label{eq:detK-root-product}
	\\[0.5em]
	\det \mathbb H
	&=
	\det X
	\prod_{\mu=1}^{d}
	\bigl(1-\xi_{\mu}\bigr)
	\bigl(1-\xi_{\mu}^{-1}\bigr).
	\label{eq:detH-root-product}
\end{align}
Substituting these expressions into
Eq.~\eqref{eq:replica-trace-determinant} gives
\begin{equation}
	\operatorname{tr}\left(T_{A_0B_t}^{\,n}\right)
	=
	\prod_{\mu=1}^{d}
	\frac{
		\left(1-\xi_{\mu}\right)^n
	}{
		1-\xi_{\mu}^{\,n}
	}.
	\label{eq:TAB-replica-moments-roots}
\end{equation}

All dependence on \(n\) is now contained in powers of the fixed roots
\(\xi_{\mu}\). 
We therefore use
Eq.~\eqref{eq:TAB-replica-moments-roots} as the analytic continuation
of the replica moments away from integer \(n\). Taking the \(n\to1\) limit of the R\'enyi entropy then yields the von Neumann entropy
\begin{equation}
	S(T_{A_0B_t})
	=
	\sum_{\mu=1}^{d}
	\left[
		-\log\left(1-\xi_{\mu}\right)
		-
		\frac{\xi_{\mu}}{1-\xi_{\mu}}
		\log\xi_{\mu}
	\right].
	\label{eq:TAB-von-Neumann-replica}
\end{equation}

\subsubsection{Spectrum}
\label{subsubsec:von-neumann-spectrum}

The Gaussian form of the matrix element in
Eq.~\eqref{eq:reduced-T-kernel-matrix-form} motivates us
to seek a right eigenfunction of Gaussian form.
Introducing the combined coordinate
\(\chi:=(q_{A_0}^{T},q_{B_t}^{T})^{T}\), we set
\begin{equation}
	\psi_0(\chi)
	=
	\exp\left(
	-\frac12\chi^T\Gamma\chi
	\right),
	\label{eq:Gaussian-base-wavefunction}
\end{equation}
where \(\Gamma\) is symmetric and has a positive-definite real
part. Acting with \(T_{A_0B_t}\) gives
\begin{equation}
    \begin{aligned}
        &\bigl(T_{A_0B_t}\psi_0\bigr)(\chi)
        \\
        &\hspace{3em}=
        \lambda_0
        \exp\left[
            -\frac12\chi^T
            \left(L-X\Sigma^{-1}X^T\right)\chi
        \right].
    \end{aligned}
    \label{eq:Gaussian-base-action}
\end{equation}
where \(\Sigma:=R+\Gamma\). Requiring \(\psi_0\) to be
an eigenfunction amounts to matching the quadratic forms
in Eqs.~\eqref{eq:Gaussian-base-wavefunction} and
\eqref{eq:Gaussian-base-action}, yielding
\(\Gamma=L-X\Sigma^{-1}X^T\), or equivalently,
\(\Sigma=E-X\Sigma^{-1}X^T\).
To generate the remaining eigenfunctions, we introduce
the source-dependent generating function
\begin{equation}
	\Phi_s(\chi)
	=
    \psi_0(\chi)
	\exp\left[
		s^T\chi
		-\frac12s^TDs
	\right],
	\label{eq:Gaussian-generating-function}
\end{equation}
where \(s\in\mathbb C^{d}\) is an auxiliary source and
\(D=D^{T}\). It can be shown that \(T_{A_0B_t}\) is bounded. As will
follow from the eigenvalue tower in
Eq.~\eqref{eq:Gaussian-Hermite-eigenvalues}, this boundedness requires
the solution \(\Sigma\) of
\(\Sigma=E-X\Sigma^{-1}X^{T}\) to satisfy \(\rho(Z)<1\), where
\(Z:=-X\Sigma^{-1}\). Under this condition, the equation admits a unique
stabilizing complex symmetric solution \cite{GuoKuoLin2011}.  
Acting with \(T_{A_0B_t}\) on \(\Phi_s\) gives
\begin{equation}
	\begin{aligned}
	\bigl(T_{A_0B_t}\Phi_s\bigr)(\chi)
	&\phantom{=}
	\\[-0.2em]
	&\hspace{-4.5em}=
	\lambda_0\psi_0(\chi)
	\exp\left[
		(Zs)^T\chi
		+\frac12s^T\Sigma^{-1}s
		-\frac12s^TDs
	\right].
	\end{aligned}
	\label{eq:generating-function-action-intermediate}
\end{equation}
We further require the quadratic source terms in Eq.~\eqref{eq:generating-function-action-intermediate} to transform under
\(s\mapsto Zs\) in the same way as the linear source term, which is
equivalent to imposing \(\Sigma^{-1}=D-Z^{T}DZ\). 
Under this condition, the generating function satisfies
\begin{equation}
	\bigl(T_{A_0B_t}\Phi_s\bigr)(\chi)
	=
	\lambda_0\,\Phi_{Zs}(\chi).
	\label{eq:generating-function-closure}
\end{equation}
Assume that \(Z\) is diagonalizable, and choose an invertible
matrix \(V\) such that
\(V^{-1}ZV=\Xi:=\operatorname{diag}(\xi_1,\ldots,\xi_d)\).
Since \(\rho(Z)<1\), all eigenvalues satisfy
\(\lvert\xi_\mu\rvert<1\).
Setting \(s=Vu\), with \(u=(u_1,\ldots,u_d)^T\), then gives
\begin{equation}
	\bigl(T_{A_0B_t}\Phi_{Vu}\bigr)(\chi)
	=
	\lambda_0\,\Phi_{V\Xi u}(\chi).
	\label{eq:generating-function-diagonal-basis}
\end{equation}
Thus, the source components transform independently as
\(u_\mu\mapsto\xi_{\mu}u_\mu\).
For
\(\boldsymbol m=(m_1,\ldots,m_{d})
\in\mathbb Z_{\geq0}^{d}\), define
\begin{equation}
	\psi_{\boldsymbol m}(\chi)
	:=
	\left.
	\left(
		\prod_{\mu=1}^{d}
		\frac{\partial^{m_\mu}}{\partial u_\mu^{m_\mu}}
	\right)
	\Phi_{Vu}(\chi)
	\right|_{u=0}.
	\label{eq:excited-eigenfunction-definition}
\end{equation}
Equivalently, \(\Phi_{Vu}(\chi)\) admits the Taylor expansion
\begin{equation}
    \Phi_{Vu}(\chi)
    =
    \sum_{\boldsymbol m\in\mathbb Z_{\geq0}^{d}}
    \frac{
        u_1^{m_1}\cdots u_d^{m_d}
    }{
        m_1!\cdots m_d!
    }
    \psi_{\boldsymbol m}(\chi).
    \label{eq:generating-function-Taylor-expansion}
\end{equation}
Acting with \(T_{A_0B_t}\) on
Eq.~\eqref{eq:generating-function-Taylor-expansion}
replaces each \(\psi_{\boldsymbol m}\) in the expansion
by \(T_{A_0B_t}\psi_{\boldsymbol m}\).
On the other hand, combining
Eqs.~\eqref{eq:generating-function-diagonal-basis} and
\eqref{eq:generating-function-Taylor-expansion} gives
the same Taylor expansion with the substitution
\(u_\mu\mapsto\xi_\mu u_\mu\) and an overall factor
of \(\lambda_0\).
Comparing the coefficients of the independent monomials
in \(u\) gives
\begin{equation}
    \bigl(T_{A_0B_t}\psi_{\boldsymbol m}\bigr)(\chi)
    =
    \lambda_0
    \left(
        \prod_{\mu=1}^{d}
        \xi_\mu^{m_\mu}
    \right)
    \psi_{\boldsymbol m}(\chi).
    \label{eq:Gaussian-excited-eigenvalue-equation}
\end{equation}
The corresponding eigenvalues are
\begin{equation}
	\lambda_{\boldsymbol m}
	=
	\lambda_0
	\prod_{\mu=1}^{d}
	\xi_{\mu}^{m_\mu},
	\qquad
	\boldsymbol m\in\mathbb Z_{\geq0}^{d}.
	\label{eq:Gaussian-Hermite-eigenvalues}
\end{equation}
One can show that
\(\psi_{\boldsymbol m}(\chi)=H_{\boldsymbol m}(\chi)\psi_0(\chi)\),
where \(H_{\boldsymbol m}(\chi)\) is the generalized multivariate Hermite
polynomial, and that \(\{\psi_{\boldsymbol m}\}\) forms a complete system
of right eigenfunctions in \(L^2(\mathbb R^d)\). Moreover, one can show
that \(T_{A_0B_t}\) is power compact. Therefore, every nonzero spectral
point is an isolated eigenvalue with finite algebraic multiplicity, while
zero is the only possible accumulation point. Combining these
properties, the eigenvalues in
Eq.~\eqref{eq:Gaussian-Hermite-eigenvalues} exhaust the entire nonzero
spectrum.

It remains to relate the eigenvalues of \(Z\) to the
roots of the polynomial \(\mathcal P(z)\) introduced in
Eq.~\eqref{eq:replica-polynomial-factorization}.
Recall that \(\Sigma=E-X\Sigma^{-1}X^T\), which implies
\(Q(z)=(Xz+\Sigma)\Sigma^{-1}(\Sigma z+X^T)\).
Together with \(Z=-X\Sigma^{-1}\), this gives
\begin{equation}
	\mathcal P(z)
	=
	\det\Sigma\,
	\det\left(I-zZ\right)
	\det\left(zI-Z\right).
	\label{eq:PAB-ZAB-factorization}
\end{equation}
Thus, the roots of \(\mathcal P(z)\) inside the unit disk
coincide with the eigenvalues \(\{\xi_\mu\}_{\mu=1}^{d}\)
of \(Z\), while the remaining roots are their reciprocals.
The normalization of \(T_{A_0B_t}\) fixes the coefficient
\(\lambda_0\). Summing the eigenvalues in
Eq.~\eqref{eq:Gaussian-Hermite-eigenvalues} gives
\(\lambda_0=\prod_{\mu=1}^{d}(1-\xi_\mu)\).
Substituting this expression into
Eq.~\eqref{eq:Gaussian-Hermite-eigenvalues}, we obtain
the complete nonzero spectrum of \(T_{A_0B_t}\):
\begin{equation}
	\operatorname{spec}(T_{A_0B_t})\setminus\{0\}
	=
	\left\{
		\prod_{\mu=1}^{d}
		\left(1-\xi_{\mu}\right)
		\xi_{\mu}^{m_\mu}
		\;\middle|\;
		\boldsymbol m\in\mathbb Z_{\geq0}^{d}
	\right\}.
	\label{eq:TAB-full-spectrum}
\end{equation}
Using this spectrum in
Eqs.~\eqref{eq:renyi-definition-reduced-spacetime} and
\eqref{eq:von-neumann-definition-reduced-spacetime}, we obtain
the R\'enyi entropy
\begin{equation}
	S_n(T_{A_0B_t})
	=
	\frac{1}{1-n}
	\sum_{\mu=1}^{d}
	\left[
		n\log\left(1-\xi_{\mu}\right)
		-
		\log\left(1-\xi_{\mu}^{\,n}\right)
	\right],
	\label{eq:TAB-Renyi-spectrum}
\end{equation}
and the von Neumann entropy
\begin{equation}
	S(T_{A_0B_t})
	=
	\sum_{\mu=1}^{d}
	\left[
		-\log\left(1-\xi_{\mu}\right)
		-
		\frac{\xi_{\mu}}{1-\xi_{\mu}}
		\log\xi_{\mu}
	\right].
	\label{eq:TAB-von-Neumann-spectrum}
\end{equation}
These expressions reproduce the results obtained earlier
from the replica method. The same construction also applies
to other operators obtained from \(T_{A_0B_t}\), once their
corresponding Gaussian kernels are determined, as detailed
in Appendix~\ref{app:derived-operators}.

\subsubsection{Computational Procedure}
\label{subsubsec:oscillator-computation-summary}

We now summarize the preceding derivation as a practical computational
procedure for the timelike entanglement entropy between the
subsystems \(A_0\) and \(B_t\). 
First, diagonalize the coupling matrix \(K\) using
Eq.~\eqref{eq:K-diagonalization}, which determines the normal frequencies
\(\omega_\alpha\) and the orthogonal matrix \(O\). Then construct
\(\Omega\), \(C\), and \(F\) from
Eqs.~\eqref{eq:Omega-definition}--\eqref{eq:F-definition}.
Next, choose the subsystems \(A_0\) and \(B_t\), restrict
\(\Omega\), \(C\), and \(F\) to the corresponding blocks, and construct
\(\mathbb M_{AB}^{(0)}\), \(\mathbb A_{AB}\), and \(\mathbb B_{AB}\)
according to Eqs.~\eqref{eq:MAB0-definition}--\eqref{eq:BAB-definition}.
The matrix \(\mathbb M_{AB}\) then follows from
Eq.~\eqref{eq:reduced-T-matrix}.
For the R\'enyi entropy, decompose \(\mathbb M_{AB}\) into the blocks
specified in Eq.~\eqref{eq:MAB-block-decomposition}, construct
\(\mathbb K^{(n)}\) according to Eq.~\eqref{eq:KABn-definition}, and
evaluate Eq.~\eqref{eq:renyi-determinant-TAB} for integer \(n\geq2\).
For the von Neumann entropy, construct \(Q(z)\) according to
Eq.~\eqref{eq:replica-polynomial-definition}, select the \(d\) roots of
\(\mathcal P(z)=\det Q(z)\) that lie inside the unit disk, and substitute them into Eq.~\eqref{eq:TAB-von-Neumann-spectrum}.
Further details on the numerical implementation are given
in Appendix~\ref{app:numerical-implementation}.

\subsection{Discretization}
\label{subsec:lattice-discretization-scalar-field}

We now discretize a free real scalar field of mass \(m\) on the interval
\([0,L]\), with continuum Hamiltonian
\begin{equation}
	H
	=
	\frac12
	\int_0^L\mathrm{d}x\,
	\left[
	\pi(t,x)^2
	+
	\bigl(\partial_x\phi(t,x)\bigr)^2
	+
	m^2\phi(t,x)^2
	\right].
\end{equation}
For each boundary condition \(\alpha\), let \(\epsilon_\alpha\) and
\(x_j^{(\alpha)}\) denote the corresponding lattice spacing and site
positions.  We define 
\begin{equation}
\begin{aligned}
	Q_j &= \sqrt{\epsilon_\alpha}\,
	\phi\!\left(t,x_j^{(\alpha)}\right),\\
	P_j &= \sqrt{\epsilon_\alpha}\,
	\pi\!\left(t,x_j^{(\alpha)}\right).
\end{aligned}
\end{equation}
These variables satisfy
\([Q_j,P_k]=\mathrm{i}\delta_{jk}\) and
\([Q_j,Q_k]=[P_j,P_k]=0\).  The lattice Hamiltonian then becomes
\begin{equation}
	H
	=
	\frac12 P^T P
	+
	\frac12 Q^T K^{(\alpha)}Q,
\end{equation}
where \(Q=(Q_1,\ldots,Q_N)^T\) and \(P=(P_1,\ldots,P_N)^T\)
collect the position and momentum operators, respectively.
We consider periodic (PBC), Dirichlet--Dirichlet (DD),
Neumann--Neumann (NN), and Dirichlet--Neumann (DN)
boundary conditions. A nearest-neighbor finite-difference
discretization gives the lattice data summarized in
Table~\ref{tab:boundary-coupling-matrices}. All four
coupling matrices are real and symmetric.  The DD and DN matrices are
positive definite for \(m^2\geq0\), whereas the NN and PBC matrices are
positive definite only for \(m^2>0\).  At \(m=0\), the latter two contain
a zero mode, which we regulate numerically by introducing a small
positive mass.

The lattice Hamiltonian is thus of the form considered in
the preceding subsection. We identify the spatial subregions
\(A_0\subset C_0\) and \(B_t\subset C_t\) with the corresponding
subsets of lattice oscillators. The reduced spacetime density
matrix \(T_{A_0B_t}\) and its R\'enyi and von Neumann entropies
can then be obtained using the construction developed there,
providing a lattice realization of timelike entanglement
between the two subregions.

\begin{table*}[t]
	\centering
	\caption{Lattice grids and coupling matrices for the four boundary
	conditions, where \(j,k=1,\ldots,N\) label the independent lattice
	sites, with the indices in the PBC case understood cyclically modulo
	\(N\).}
	\label{tab:boundary-coupling-matrices}
	\small
	\renewcommand{\arraystretch}{1.5}
	\setlength{\tabcolsep}{5pt}
	\begin{ruledtabular}
	\begin{tabular}{@{}ccccc@{}}
		\(\alpha\)
		&
		boundary condition
		&
		\(\epsilon_\alpha\)
		&
		\(x_j^{(\alpha)}\)
		&
		\(K_{jk}^{(\alpha)}\)
		\\
		\hline
		\(\mathrm{PBC}\)
		&
		\(\phi(t,x+L)=\phi(t,x)\)
		&
		\(L/N\)
		&
		\((j-1)\epsilon_{\mathrm{PBC}}\)
		&
		\(\displaystyle
		m^2\delta_{jk}
		+
		\left(
		2\delta_{jk}
		-
		\delta_{j,k+1}
		-
		\delta_{j,k-1}
		\right)
		\big/\epsilon_{\mathrm{PBC}}^2\)
		\\
		\(\mathrm{DD}\)
		&
		\(\phi(t,0)=\phi(t,L)=0\)
		&
		\(L/(N+1)\)
		&
		\(j\epsilon_{\mathrm{DD}}\)
		&
		\(\displaystyle
		m^2\delta_{jk}
		+
		\left(
		2\delta_{jk}
		-
		\delta_{j,k+1}
		-
		\delta_{j,k-1}
		\right)
		\big/\epsilon_{\mathrm{DD}}^2\)
		\\
		\(\mathrm{NN}\)
		&
		\(\partial_x\phi(t,0)=\partial_x\phi(t,L)=0\)
		&
		\(L/(N-1)\)
		&
		\((j-1)\epsilon_{\mathrm{NN}}\)
		&
		\(\displaystyle
		m^2\delta_{jk}
		+
		\left[
		\bigl(2-\delta_{j1}-\delta_{jN}\bigr)\delta_{jk}
		-
		\delta_{j,k+1}
		-
		\delta_{j,k-1}
		\right]
		\big/\epsilon_{\mathrm{NN}}^2\)
		\\
		\(\mathrm{DN}\)
		&
		\(\phi(t,0)=0,\;\partial_x\phi(t,L)=0\)
		&
		\(L/N\)
		&
		\(j\epsilon_{\mathrm{DN}}\)
		&
		\(\displaystyle
		m^2\delta_{jk}
		+
		\left[
		\bigl(2-\delta_{jN}\bigr)\delta_{jk}
		-
		\delta_{j,k+1}
		-
		\delta_{j,k-1}
		\right]
		\big/\epsilon_{\mathrm{DN}}^2\)
	\end{tabular}
	\end{ruledtabular}
\end{table*}

\section{Covariance Matrix Method}
\label{sec:covariance-matrix-formulation}

The covariance-matrix method provides a standard approach to computing
entanglement entropy in Gaussian states
\cite{Weedbrook:2011wxo,Eisert:2008ur,Audenaert:2002xfl,
Demarie:2012hxi,Cramer:2005mx}. In this section, we extend this
method to timelike entanglement in bosonic systems, providing
an alternative to the approach developed in the preceding section
and independently verifying the results of \cite{Wang:2026hxj}.

\emph{Construction.}
Let \(A_0\) and \(B_t\) denote subsystems of the same physical
system at times \(0\) and \(t\), containing \(\lvert A\rvert\) and
\(\lvert B\rvert\) bosonic modes.  On the tensor-product
Hilbert space, we introduce the combined phase-space operator
\(\mathcal R:=(Q_{A_0}^{T},P_{A_0}^{T},
Q_{B_t}^{T},P_{B_t}^{T})^{T}\) together with the symplectic-form matrix
\(\mathbb J:=\mathbb J_A\oplus\mathbb J_B\), where
\begin{equation}
\mathbb J_{A(B)}
=
\begin{pmatrix}
0&\mathbb I_{\lvert A(B)\rvert}\\
-\mathbb I_{\lvert A(B)\rvert}&0
\end{pmatrix}.
\label{eq:subsystem-symplectic-forms}
\end{equation}
Because the modes associated with \(A_0\) and \(B_t\) act on distinct
Hilbert-space factors, they commute with each other. The canonical
commutation relations therefore take the form
\begin{equation}
[\mathcal R_i,\mathcal R_j]
=
\mathrm i\mathbb J_{ij}.
\label{eq:canonical-commutation-relations}
\end{equation} 

For
\(\eta=(\eta_A^{T},\eta_B^{T})^{T}\in\mathbb R^{2d}\), where
\(d:=\lvert A\rvert+\lvert B\rvert\), we define the Weyl operator
\begin{equation}
W(\eta)
=
\exp\!\left(\mathrm i\eta^{T}\mathcal R\right),
\label{eq:weyl-operator-definition}
\end{equation}
and the characteristic function
\begin{equation}
\chi(\eta)
=
\operatorname{tr}\!\left[
T_{A_0B_t}W(\eta)
\right].
\label{eq:characteristic-function-definition}
\end{equation}
The characteristic function uniquely determines \(T_{A_0B_t}\) through
the inverse Weyl transform,
\begin{equation}
T_{A_0B_t}
=
\frac{1}{(2\pi)^d}
\int_{\mathbb R^{2d}}
\mathrm d^{2d}\eta\,
\chi(-\eta)W(\eta).
\label{eq:two-time-inverse-weyl-transform}
\end{equation}
Here, the Weyl operator factorizes across the two tensor
factors. Thus, Eq.~\eqref{eq:reduced-spacetime-density-matrix-correlator}
gives
\begin{equation}
\chi(\eta)
=
\left\langle
\exp\!\left(\mathrm i\eta_A^{T}R_A(0)\right)
\exp\!\left(\mathrm i\eta_B^{T}R_B(t)\right)
\right\rangle_{\rho_0}.
\label{eq:two-time-characteristic-physical-correlator}
\end{equation}

For the centered Gaussian state considered here, the characteristic
function has the form
\begin{equation}
\chi(\eta)
=
\exp\!\left[
-\frac{1}{2}
\eta^{T}\mathbb C\eta
\right],
\qquad
\mathbb C^{T}=\mathbb C.
\label{eq:gaussian-two-time-characteristic-function}
\end{equation}
The entries of the covariance matrix are explicitly 
\begin{widetext}
\begin{equation}
\mathbb C=
\begin{pmatrix}
\left\langle Q_A(0)Q_A^T(0)\right\rangle
&
\left\langle Q_A(0)P_A^T(0)\right\rangle
-\dfrac{\mathrm i}{2}\mathbb I_{\lvert A\rvert}
&
\left\langle Q_A(0)Q_B^T(t)\right\rangle
&
\left\langle Q_A(0)P_B^T(t)\right\rangle
\\[0.9em]
\left\langle P_A(0)Q_A^T(0)\right\rangle
+\dfrac{\mathrm i}{2}\mathbb I_{\lvert A\rvert}
&
\left\langle P_A(0)P_A^T(0)\right\rangle
&
\left\langle P_A(0)Q_B^T(t)\right\rangle
&
\left\langle P_A(0)P_B^T(t)\right\rangle
\\[0.9em]
\left\langle Q_A(0)Q_B^T(t)\right\rangle^{T}
&
\left\langle P_A(0)Q_B^T(t)\right\rangle^{T}
&
\left\langle Q_B(t)Q_B^T(t)\right\rangle
&
\left\langle Q_B(t)P_B^T(t)\right\rangle
-\dfrac{\mathrm i}{2}\mathbb I_{\lvert B\rvert}
\\[0.9em]
\left\langle Q_A(0)P_B^T(t)\right\rangle^{T}
&
\left\langle P_A(0)P_B^T(t)\right\rangle^{T}
&
\left\langle P_B(t)Q_B^T(t)\right\rangle
+\dfrac{\mathrm i}{2}\mathbb I_{\lvert B\rvert}
&
\left\langle P_B(t)P_B^T(t)\right\rangle
\end{pmatrix}.
\label{eq:ordered-two-time-covariance-entries}
\end{equation}
\end{widetext}

We
now compute the \(n\)-th moment \(\operatorname{tr}(T_{A_0B_t}^{\,n})\). The Baker--Campbell--Hausdorff formula gives
\begin{equation}
W(\eta_1)\cdots W(\eta_n)
=
\exp\!\left[
-\frac{\mathrm i}{2}
\sum_{r<s}
\eta_r^{T}\mathbb J\eta_s
\right]
W\!\left(\sum_{r=1}^{n}\eta_r\right).
\label{eq:weyl-composition-law}
\end{equation}
The Weyl trace identity is
\begin{equation}
\operatorname{tr}W(\eta)
=
(2\pi)^d
\delta^{(2d)}(\eta).
\label{eq:weyl-trace-identity}
\end{equation}
Applying the inverse Weyl transform \(n\) times and using the above
identities, we obtain
\begin{align}
\operatorname{tr}
\left(
T_{A_0B_t}^{\,n}
\right)
&=
\frac{1}{(2\pi)^{d(n-1)}}
\int
\prod_{r=1}^{n}
\mathrm d^{2d}\eta_r\,
\delta^{(2d)}
\left(
\sum_{r=1}^{n}\eta_r
\right)
\nonumber\\
&\quad\times
\exp\!\left[
-\frac{1}{2}
\sum_{r=1}^{n}
\eta_r^{T}\mathbb C\eta_r
-\frac{\mathrm i}{2}
\sum_{r<s}
\eta_r^{T}\mathbb J\eta_s
\right].
\label{eq:trace-power-constrained-integral}
\end{align}

We eliminate one integration variable using the delta-function
constraint and introduce the cumulative variables
\(\theta_r:=\eta_1+\cdots+\eta_r\), with
\(\theta_0=\theta_n=0\).  The exponent then takes the form
\(-\frac12\theta^{T}\mathbb G^{(n)}\theta\), where
\(\mathbb G^{(n)}\) is block tridiagonal.  Its diagonal blocks are
\(2\mathbb C\), and its upper and lower off-diagonal blocks are
\(-\mathbb C+\frac{\mathrm i}{2}\mathbb J\) and
\(-\mathbb C-\frac{\mathrm i}{2}\mathbb J\), respectively.
Evaluating the Gaussian integral then yields
\(\operatorname{tr}(T_{A_0B_t}^{\,n})
=1/\sqrt{\det\mathbb G^{(n)}}\).
We now introduce the polynomial
\begin{equation}
p_n(x)
=
\left(x+\frac12\right)^n
-
\left(x-\frac12\right)^n.
\label{eq:pn-definition}
\end{equation}
The determinant of the block-tridiagonal matrix \(\mathbb G^{(n)}\) can then
be expressed as
\begin{equation}
\det\mathbb G^{(n)}
=
(-1)^{d(n-1)}
\det p_n\!\left(\mathrm i\mathbb J\mathbb C\right).
\label{eq:det-An-polynomial}
\end{equation}
Because \(\mathbb C\) is symmetric and \(\mathbb J\) is the canonical
symplectic matrix, \(\mathrm i\mathbb J\mathbb C\) is a Hamiltonian
matrix. Its eigenvalues therefore occur in opposite pairs:
\begin{equation}
\operatorname{spec}
\left(
\mathrm i\mathbb J\mathbb C
\right)
=
\left\{
+\nu_1,-\nu_1,\ldots,
+\nu_d,-\nu_d
\right\}.
\label{eq:paired-spectrum}
\end{equation}
Choose one eigenvalue \(\nu_\mu\) from each pair such that
\(\operatorname{Re}\nu_\mu>0\), and define
\(\xi_\mu:=(\nu_\mu-\frac12)/(\nu_\mu+\frac12)\), so that
\(\lvert\xi_\mu\rvert<1\).
Evaluating \(p_n\) on the paired spectrum and substituting the result
into
\(\operatorname{tr}(T_{A_0B_t}^{\,n})
=1/\sqrt{\det\mathbb G^{(n)}}\), we obtain
\begin{equation}
\operatorname{tr}
\left(
T_{A_0B_t}^{\,n}
\right)
=
\prod_{\mu=1}^{d}
\frac{
\left(1-\xi_\mu\right)^n
}{
1-\xi_\mu^{\,n}
},
\label{eq:covaraince-TAB-replica-moments-roots}
\end{equation}

Unlike the covariance-matrix formulation of spacelike entanglement,
where Williamson's theorem directly determines the spectrum of the
reduced density matrix, there seems to be no analogous theorem for the
generally non-Hermitian spacetime density matrix. Nevertheless, its
moments can still be evaluated explicitly, as shown above, and
Eq.~\eqref{eq:covaraince-TAB-replica-moments-roots} is identical to
Eq.~\eqref{eq:TAB-replica-moments-roots}. We may therefore deduce that
its nonzero spectrum takes the same form as in the preceding section
and is generated by \(\{\xi_\mu\}_{\mu=1}^{d}\), namely,
\begin{equation}
    \operatorname{spec}(T_{A_0B_t})\setminus\{0\}
    =
    \left\{
        \prod_{\mu=1}^{d}
        \left(1-\xi_\mu\right)\xi_\mu^{m_\mu}
        \;\middle|\;
        \boldsymbol m\in\mathbb Z_{\geq0}^{d}
    \right\}.
    \label{eq:covariance-TAB-spectrum}
\end{equation}
It is worth noting that the equal-time diagonal blocks of
\(\mathbb C\) are precisely the covariance matrices appearing in the
standard treatment of spacelike entanglement. The procedure leading
from \(\mathbb C\) to the spectrum in
Eq.~\eqref{eq:covariance-TAB-spectrum} is likewise formally identical
to the standard covariance-matrix construction. The only difference is
that the off-diagonal blocks of \(\mathbb C\) now contain unequal-time
correlations between \(A_0\) and \(B_t\). When these off-diagonal blocks
vanish, the characteristic function in
Eq.~\eqref{eq:gaussian-two-time-characteristic-function} factorizes
into the characteristic functions of \(\rho_{A_0}\) and
\(\rho_{B_t}\). Since the Weyl operator also factorizes across the
two tensor factors, as used in
Eq.~\eqref{eq:two-time-characteristic-physical-correlator},
the inverse Weyl transform in
Eq.~\eqref{eq:two-time-inverse-weyl-transform} separates into two
independent transforms, and \(T_{A_0B_t}\) factorizes exactly into
\(\rho_{A_0}\otimes\rho_{B_t}\).

It is also worth noting that the construction developed above applies
equally to other operators obtained from \(T_{A_0B_t}\) once their
corresponding covariance matrices are determined, as detailed in
Appendix~\ref{app:derived-operators}.

\emph{Computational Procedure.}
We now summarize the preceding derivation as a practical computational procedure.
First, choose the subsystems \(A_0\) and \(B_t\) and construct
\(\mathbb J\) according to Eq.~\eqref{eq:subsystem-symplectic-forms}.
Next, evaluate the relevant correlation functions and construct
\(\mathbb C\) according to
Eq.~\eqref{eq:ordered-two-time-covariance-entries}. Diagonalizing
\(\mathrm i\mathbb J\mathbb C\) gives eigenvalues in opposite pairs.
From each pair, select the eigenvalue with positive real part, denoted by
\(\{\nu_\mu\}_{\mu=1}^{d}\). The Rényi entropy is then
\begin{equation}
S_n(T_{A_0B_t})
=
\frac{1}{n-1}
\sum_{\mu=1}^{d}
\log\left[
\left(\nu_\mu+\frac12\right)^n
-
\left(\nu_\mu-\frac12\right)^n
\right],
\end{equation}
and the von Neumann entropy is
\begin{equation}
\begin{aligned}
S(T_{A_0B_t})
=
\sum_{\mu=1}^{d}
\Bigg[
&\left(\nu_\mu+\frac12\right)
\log\left(\nu_\mu+\frac12\right)
\\
&\hspace{2em}-
\left(\nu_\mu-\frac12\right)
\log\left(\nu_\mu-\frac12\right)
\Bigg].
\label{eq:Covariance_vN}
\end{aligned}
\end{equation}
Further details on the numerical implementation are given
in Appendix~\ref{app:numerical-implementation}.

The covariance-matrix method reproduces all the results
obtained for the vacuum state in the preceding section.
Compared with the Gaussian kernel method, it is more
straightforward and computationally efficient, as it requires
only the two-point correlation functions rather than the explicit
construction of the reduced spacetime density matrix.
Moreover, while the Gaussian kernel must in general be
derived separately for different initial states, the covariance-matrix
formulation applies directly to arbitrary centered Gaussian states.

\section{Timelike Entanglement in the Vacuum}
\label{sec:vacuum-entanglement}

The covariance-matrix method exactly reproduces all results obtained in
\cite{Wang:2026hxj}. Since it is computationally more efficient, we adopt it throughout most of this work and further validate it below in several additional settings.

\subsection{Two Intervals on the Infinite Line}
The covariance-matrix method can be applied directly to an infinite
system, since it requires only correlation functions involving the
selected finite subsystems. After discretization, the scalar field on
the infinite line becomes an infinite harmonic-oscillator chain, whose
correlation functions in a given state are determined using the
dispersion relation. By contrast, discretizing the scalar field on a
finite interval leads to a finite harmonic-oscillator chain, whose correlation functions are determined by diagonalizing
the corresponding coupling matrix given in
Table~\ref{tab:boundary-coupling-matrices}. Since these calculations are straightforward, we use the resulting correlation functions below without displaying the intermediate steps.

Let \(A_0=[a,b]\) and \(B_t=[c,d]\) be intervals on the
infinite line, with lengths \(\ell_A=b-a\) and
\(\ell_B=d-c\), respectively.
Using the results of \cite{Calabrese:2009ez}, we obtain
\begin{equation}
	S_n
	=
	c_n
	-
	\frac{n+1}{12n}\log Q
	+
	\frac{1}{2(n-1)}
	\sum_{k=1}^{n-1}
	\log\mathcal I_{k/n}(x,\bar x),
	\label{eq:infinite-line-renyi}
\end{equation}
where \(c_n\) is a time-independent normalization constant, \(x\) and
\(\bar x\) are independent Lorentzian infinite-line cross ratios,
\(Q\) is the Lorentzian infinite-line kinematic factor, and
\(\mathcal I_{k/n}(x,\bar x)\) is the quantum contribution from the
\(k/n\) replica monodromy sector. The details of the derivation are shown in Appendix~\ref{app:infinite-line-twist-correlator}. Here and below, all multivalued functions are initialized on their principal branches, with their phases tracked continuously along the continuation path. Once \(c_n\) is fixed, Eq.~\eqref{eq:infinite-line-renyi} contains no further adjustable parameters.

\begin{figure*}[t]
    \centering

    \begin{minipage}[t]{\columnwidth}
        \centering
        \makebox[\linewidth][c]{%
            \hspace*{-0.29cm}%
            \includegraphics[width=0.953\linewidth]
            {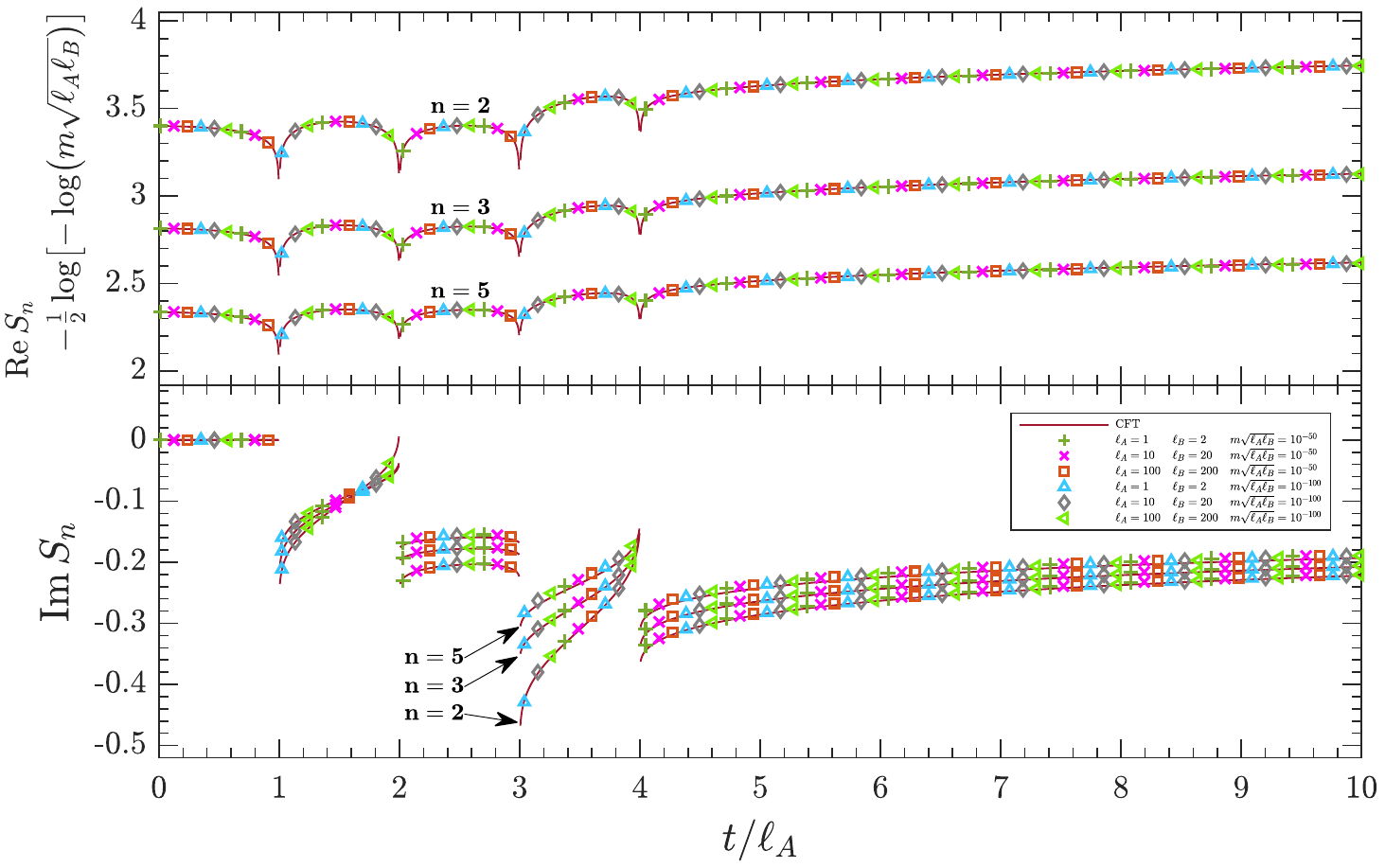}%
            \hspace*{0.29cm}%
        }
    \end{minipage}
    \hfill
    \begin{minipage}[t]{\columnwidth}
    \centering
    \makebox[\linewidth][c]{%
        \hspace*{-0.22cm}%
        \raisebox{0.05cm}{%
            \includegraphics[
                width=0.945\linewidth,
                height=0.587\linewidth
            ]{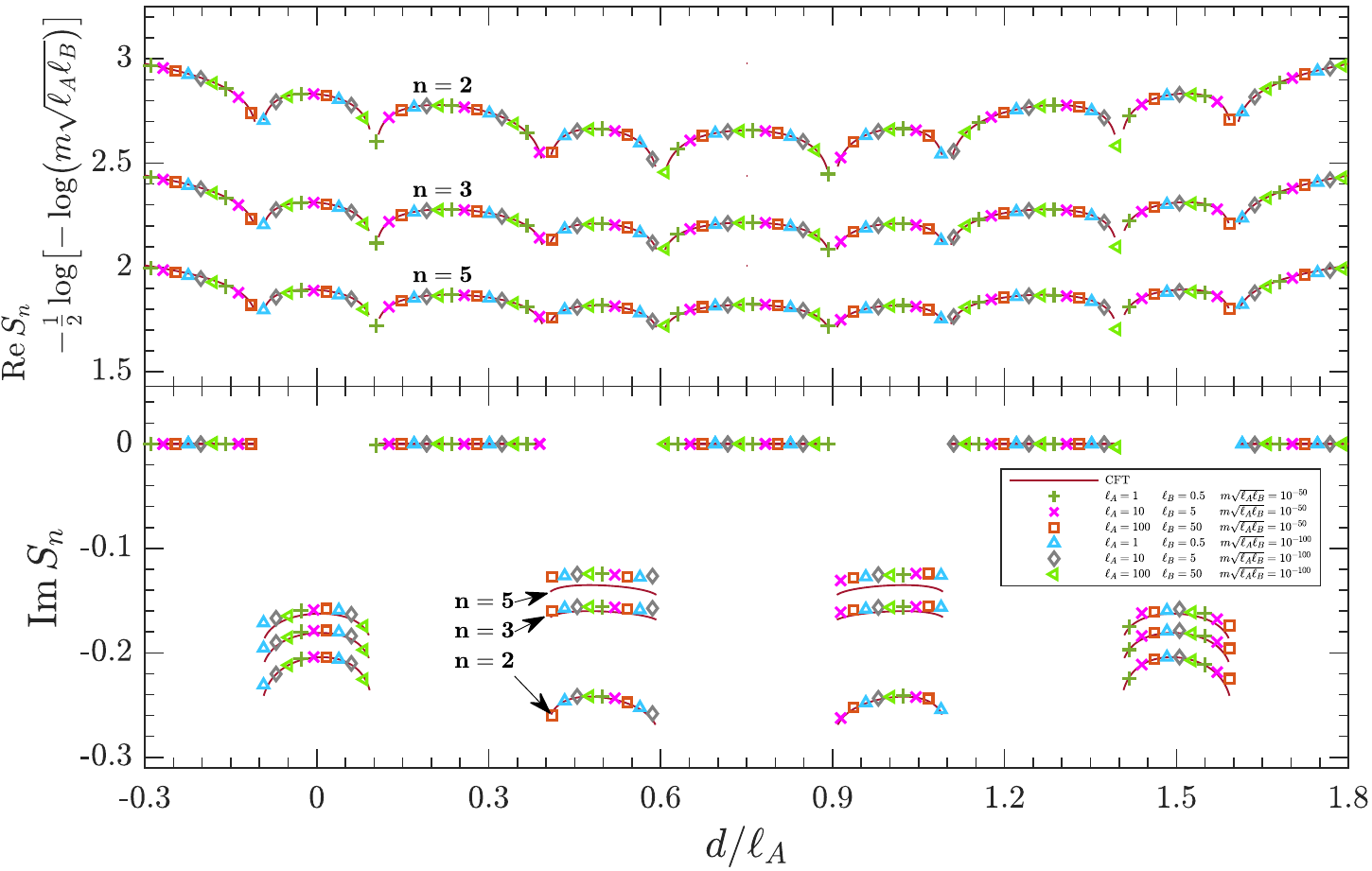}%
        }%
        \hspace*{0.22cm}%
    }
    \end{minipage}

    \caption{R\'enyi entropies for the infinite-line geometry with
    lattice spacing \(\epsilon=\ell_A/1000\). The left panel
    corresponds to a scan in the time separation with fixed spatial
    intervals, where \((a,b,c,d)/\ell_A=(0,1,2,4)\). The right
    panel corresponds to a spatial scan with fixed time separation,
    where \(t/\ell_A=0.1\) and \((a,b,c,d)/\ell_A=(0,1,d/\ell_A-0.5,d/\ell_A)\). An additive shift is applied to the real part to remove the universal divergent term.}
    \label{fig:infinite-line-renyi-combined}
\end{figure*}

The left panel of Fig.~\ref{fig:infinite-line-renyi-combined}
shows good agreement between the lattice and continuum results. The imaginary part of the entropy
vanishes when \(A_0\) and \(B_t\) are causally disconnected, and both
the real and imaginary parts change sharply whenever a pair of endpoints
becomes null separated. These light-cone singularities do not recur, in contrast to the periodic-boundary case studied in \cite{Wang:2026hxj}, since the light cones emanating from the endpoints propagate toward spatial
infinity rather than wrapping around the circle and producing further
singularities.

We next consider a spatial scan in which \(A_0=[a,b]\), the time
separation \(t\), and the length \(\ell_B=d-c\) of \(B_t=[c,d]\) are
held fixed, while \(B_t\) is translated from left to right by varying
\(c\) and \(d\) simultaneously. The corresponding continuum result is
again given by Eq.~\eqref{eq:infinite-line-renyi}.
The right panel of Fig.~\ref{fig:infinite-line-renyi-combined}
shows good agreement between the lattice and continuum results.
As \(B_t\) is translated, both the real and imaginary parts change
sharply whenever a pair of endpoints becomes null separated. The
imaginary part vanishes in the intervals where all four twist-operator
insertions are pairwise spacelike. 

\subsection{Reality of R\'enyi Entropies}

An interesting observation from the spatial scan shown in
the right panel of Fig.~\ref{fig:infinite-line-renyi-combined}
is that the R\'enyi entropies remain real in certain configurations
even when the two subregions are causally connected.
A similar phenomenon was observed in our previous
work~\cite{Wang:2026hxj} for a massless scalar field on
a strip with Dirichlet boundary condition.

In the present case, this behavior admits a simple
geometric interpretation. Although the two subregions
are causally connected, the four twist-operator insertion
points are pairwise spacelike separated. They can therefore
be placed on a common achronal Cauchy surface and
arbitrarily reordered by microcausality. The resulting
correlator can then be reinterpreted as a replica moment
of either an ordinary reduced density matrix on that
surface or its partial transpose. As we explain below,
these moments are real and, for bosonic Gaussian states,
strictly positive.

\begin{figure}[b]
	\centering
	\hspace{0cm}
	\includegraphics[width=0.56\columnwidth]
	{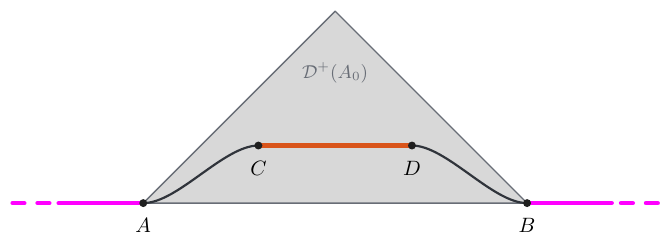}
	\caption{Schematic illustration of the common achronal Cauchy surface
    \(\Sigma\) and the subregions retained in \(\rho_{IE}\). The interior
    region \(I\) between \(C\) and \(D\) is shown in red, while the exterior region \(E\) outside the interval between \(A\) and \(B\) is shown in blue.}
	\label{fig:middle-reality-window-cauchy-surface}
\end{figure}

We first consider the three central intervals with vanishing
imaginary part in the right panel of
Fig.~\ref{fig:infinite-line-renyi-combined}. Since the analysis is
essentially the same in all three cases, we focus on the middle interval,
where \(B_t\) lies entirely within the causal domain of \(A_0\),
corresponding to \(0.6<d/\ell_A<0.9\).
Denote the four twist-operator insertion points by
\(A=(a,0)\), \(B=(b,0)\), \(C=(c,t)\), and \(D=(d,t)\).
The corresponding moment of \(T_{A_0B_t}\) is
\begin{equation}
	\operatorname{tr}\!\left(T_{A_0B_t}^{\,n}\right)
	=
	\left\langle
	\sigma_n(a,0)
	\widetilde{\sigma}_n(b,0)
	\sigma_n(c,t)
	\widetilde{\sigma}_n(d,t)
	\right\rangle .
\end{equation}
Since the four twist operators are pairwise spacelike, microcausality
allows them to be arbitrarily reordered. In particular,
\begin{equation}
	\operatorname{tr}\!\left(T_{A_0B_t}^{\,n}\right)
	=
	\left\langle
	\sigma_n(c,t)
	\widetilde{\sigma}_n(d,t)
	\widetilde{\sigma}_n(b,0)
	\sigma_n(a,0)
	\right\rangle .
	\label{eq:middle-window-reordered-correlator}
\end{equation}
Let \(I\) and \(E\) denote the interior and exterior
regions, respectively, on the Cauchy surface \(\Sigma\)
shown in Fig.~\ref{fig:middle-reality-window-cauchy-surface}, and let
\(\rho_{IE}\) be their reduced density matrix. The reordered correlator
in Eq.~\eqref{eq:middle-window-reordered-correlator} is precisely the
replica moment of its partial transpose with respect to the \(E\) factor. Hence,
\begin{equation}
	\operatorname{tr}\!\left(T_{A_0B_t}^{\,n}\right)
	=
	\operatorname{tr}\!\left[
		\left(\rho_{IE}^{T_E}\right)^n
	\right].
	\label{eq:middle-window-partial-transpose-identity}
\end{equation}
Since \(\rho_{IE}\) is Hermitian and positive semidefinite, its partial
transpose \(\rho_{IE}^{T_E}\) remains Hermitian, although it need not be
positive semidefinite and may have negative eigenvalues.
Equation~\eqref{eq:middle-window-partial-transpose-identity} therefore
implies that
\(\operatorname{tr}(T_{A_0B_t}^{\,n})\) is real for every positive
integer \(n\). In particular, all even moments are strictly positive, since
they are sums of even powers of real eigenvalues and cannot vanish because
\(\operatorname{tr}(\rho_{IE}^{T_E})
=\operatorname{tr}(\rho_{IE})=1\).
For a Gaussian state, the above conclusion can be strengthened
to strict positivity. In the present setting, the linear evolution
to the Cauchy surface \(\Sigma\) and the subsequent reduction to \(I\cup E\) preserve Gaussianity, so that \(\rho_{IE}\) is also a bosonic
Gaussian state \cite{Torre:1998eq,Mandrysch:2024vwl}. The strict positivity of all positive-integer
moments of the partial transpose of a bosonic Gaussian density
matrix in \cite{Vidal:2002zz,Eisler:2016bfd} then implies, through
Eq.~\eqref{eq:middle-window-partial-transpose-identity}, that
\(\operatorname{tr}(T_{A_0B_t}^{\,n})\) is strictly positive
for every positive integer \(n\).

We next consider the two outer intervals in the right panel of
Fig.~\ref{fig:infinite-line-renyi-combined}, where \(A_0\)
and \(B_t\) are spacelike separated. The two regions can then be placed on a common achronal Cauchy surface, and \(T_{A_0B_t}\) can be identified with the ordinary reduced density matrix of \(A_0\cup B_t\) on that surface. Consequently, \(\operatorname{tr}(T_{A_0B_t}^{\,n})>0\) for every positive integer \(n\). The same conclusion can also be seen directly from the definition of the spacetime density matrix itself. Following the argument in the Supplemental Material of \cite{Wang:2026hxj}, the spacelike
separation of \(A_0\) and \(B_t\) implies that the field operators
supported in these two regions commute. Consequently, the Weyl
operators associated with these two regions commute, and so do their
local operator algebras. It then follows that \(T_{A_0B_t}\) is positive
semidefinite, since its trace pairing with every positive operator on
the tensor-product Hilbert space is nonnegative. Thus, \(\operatorname{tr}(T_{A_0B_t}^{\,n})>0\) for every positive integer \(n\).

It is worth emphasizing that a vanishing imaginary part of the R\'enyi
entropy does not imply that \(A_0\) and \(B_t\) are causally
disconnected. In particular, the three central intervals with vanishing
imaginary part in the right panel of
Fig.~\ref{fig:infinite-line-renyi-combined} correspond to
configurations in which the two regions remain causally connected.

\subsection{von Neumann Entropy and Entanglement Spectrum}

So far, we have focused on R\'enyi entropies at integer
\(n\geq 2\). In general, obtaining the von Neumann entropy
from the replica approach requires an analytic continuation
in the replica index \(n\). For instance, in the case of the four-point function of twist operators on the infinite line, the
continuation of the sum over the hypergeometric functions
\(F_{k/n}\) developed in \cite{Calabrese:2009ez} yields the
correct von Neumann entropy. For timelike configurations,
however, the two cross ratios are generally complex and
independent. Directly applying the same continuation does
not, in general, reproduce our lattice results. A systematic
treatment of the replica continuation in the timelike
regime remains an open problem.

Let \(A_0=[0,a]\) and \(B_t=[a,L]\) be intervals on a strip of length
\(L\). For the NN boundary condition, consider the controlled short-time window \(\epsilon_{\rm lat}\ll t\ll a\), where \(\epsilon_{\rm lat}\) denotes the lattice spacing. In this regime, the leading behavior is
\begin{equation}
	S_{n,\mathrm{NN}}
	=
	c_{n,\mathrm{NN}}
	+
	\frac{n+1}{6n}\log\frac{t}{\epsilon_{\rm lat}}
	-
	\frac{\mathrm{i}\pi(n+1)}{12n}
	+
	O\!\left(\frac{t^2}{L^2}\right),
    \label{eq:NN_short_time}
\end{equation}
\begin{figure}[t]
    \centering
    \makebox[\columnwidth][c]{%
        \hspace*{-0.19cm}%
        \includegraphics[width=0.93\columnwidth]{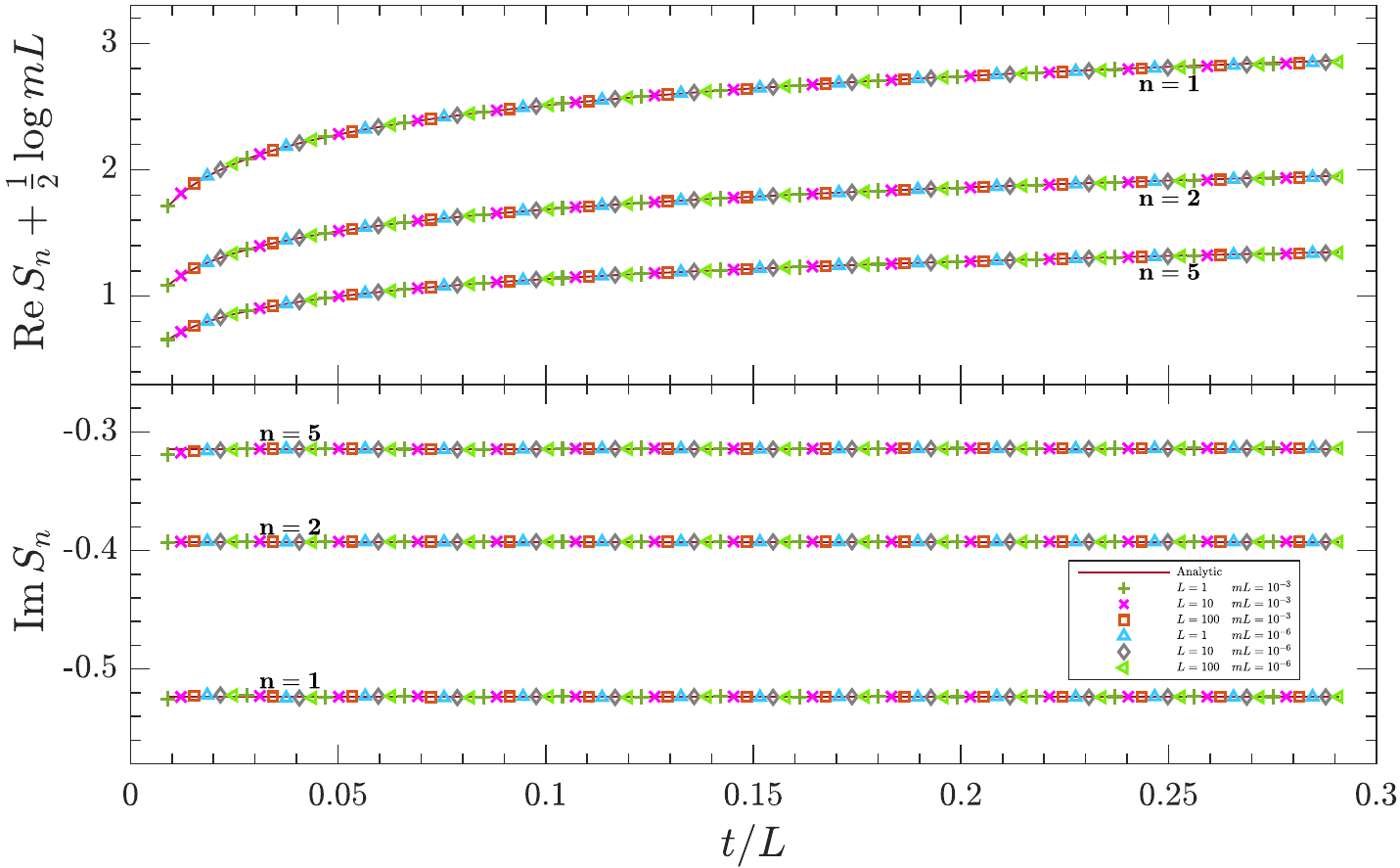}%
        \hspace*{0.19cm}%
    }
    \caption{R\'enyi and von Neumann entropies for the NN boundary condition as functions of \(t/L\), with \(N=5000\) lattice sites in total and \(a/L=0.3\). An additive shift is applied to the real part to remove the universal divergent term.}
    \label{fig:vN}
\end{figure}
which coincides with the infinite-line result, indicating that boundary
effects are negligible in the short-time limit. The derivation is presented in Appendix~\ref{app:strip-lorentzian-complementary}. This universal timelike R\'enyi entropy associated with one time interval has previously been studied in both field theory \cite{Guo:2024lrr,Xu:2024yvf} and holography~\cite{Bernamonti:2026pxo}. 
Although the replica continuation to \(n\to1\) is generally less
straightforward for timelike R\'enyi entropies than for their spacelike
counterparts, the present short-time expression yields the
corresponding von Neumann entropy simply by setting \(n=1\).
Fig.~\ref{fig:vN} shows good agreement between the lattice and continuum results. This indicates that the timelike entanglement entropy associated with a temporal interval exhibits universal real and imaginary parts, consistent with previous holographic studies~\cite{Doi:2022iyj,Heller:2024whi}.

Since Eq.~\eqref{eq:NN_short_time} coincides with the timelike
R\'enyi entropy of two complementary semi-infinite regions on the
infinite line, it is natural to expect that the spectrum of
\(T_{A_0B_t}\) approaches the corresponding infinite-line spectrum in
the same short-time limit. The Euclidean two-point twist correlator
underlying this configuration is the same as that associated with a
single spatial interval. For the latter, the universal scaling behavior
of the eigenvalues of the reduced density matrix derived in
\cite{Calabrese:2008iby} can be expressed schematically as
\begin{equation}
    \lambda(s)
    \sim
    \exp\left(
        -b-\frac{s}{b}
    \right),
    \label{eq:calabrese-lefevre-spectrum-scaling}
\end{equation}
where \(s\geq0\) and \(b\) is determined by the largest eigenvalue. 
In the spacelike setting, \(b\) is real and positive, so
the eigenvalues lie on the positive real axis. In the present
short-time limit, analytic continuation of the underlying Euclidean
correlator to Lorentzian signature renders \(b\) complex. This
motivates the conjecture that
Eq.~\eqref{eq:calabrese-lefevre-spectrum-scaling} continues to hold,
with the eigenvalues distributed along a logarithmic spiral in the
complex plane.

Before examining the spectrum of \(T_{A_0B_t}\), we first note
that for the pure initial state and complementary spatial
regions considered here, the following identity holds
\cite{Milekhin:2025ycm}:
\begin{equation}
	\operatorname{tr}\!\left(T_{A_0B_t}^{\,n}\right)
	=
	\operatorname{tr}\!\left[
		\left(T_{A_0A_t}^{T_{A_t}}\right)^n
	\right].\label{eq:partial_transpose}
\end{equation}
Consequently, \(T_{A_0B_t}\) and \(T_{A_0A_t}^{T_{A_t}}\) have the
same nonzero spectrum. As shown in Eq.~\eqref{eq:TAB-full-spectrum}, however, their spectra are generated by different numbers of parameters 
\(\xi_\mu\). Equality of the two nonzero spectra therefore requires the two parameter sets to share the same nonzero values, including their multiplicities, while all remaining parameters vanish. In practice, we compute the two sets of spectral parameters independently
and match their common nonzero values within numerical tolerance. This
typically leaves only a small number of common nonzero parameters. The
remaining numerically negligible values are treated as the vanishing
parameters described above and therefore make no contribution to the
nonzero spectrum.

\begin{figure}[t]
    \centering
    \makebox[\columnwidth][c]{%
        \hspace*{-0.19cm}%
        \includegraphics[width=0.92\columnwidth]{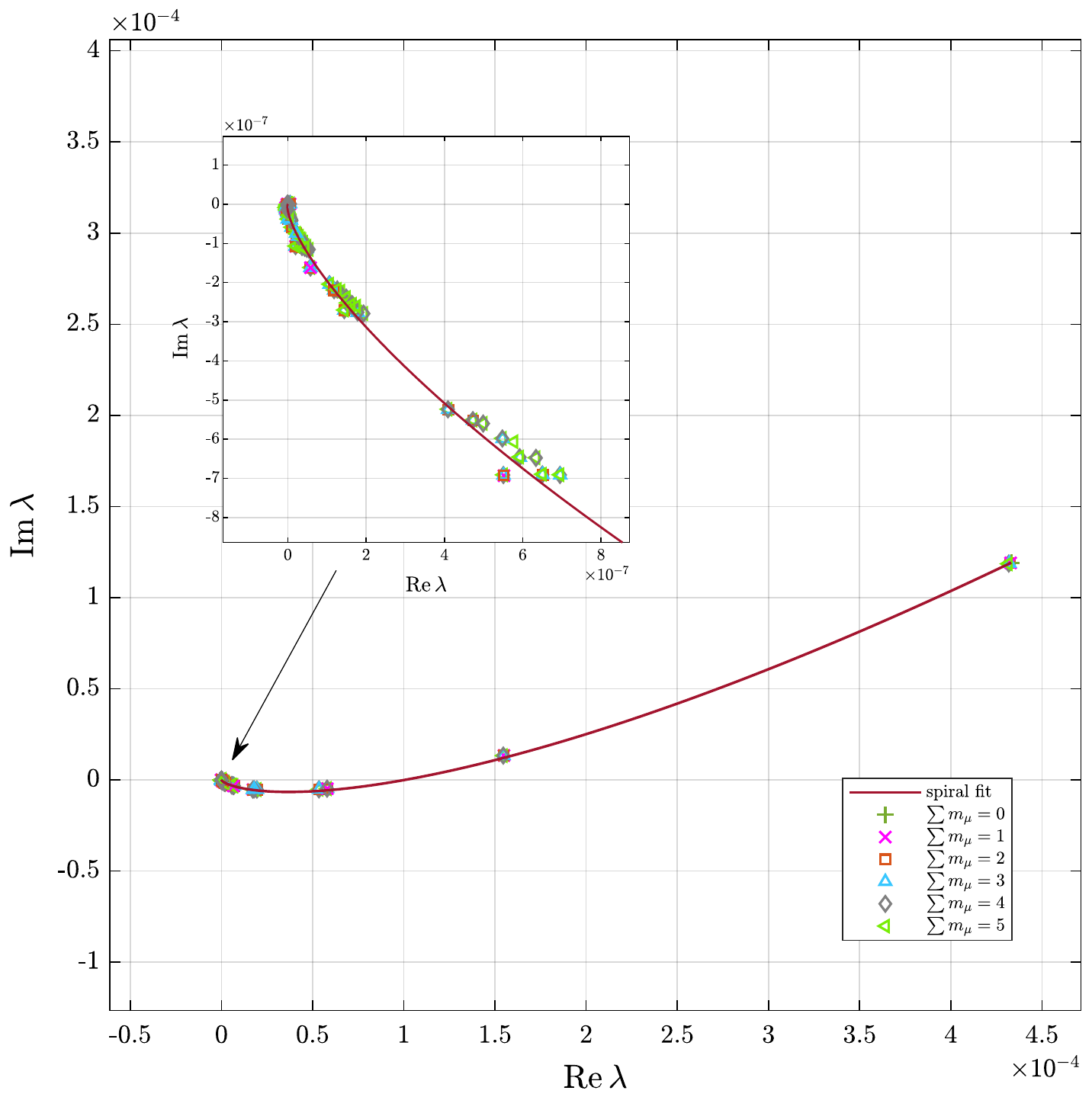}%
        \hspace*{0.19cm}%
    }
    \caption{Distribution of the eigenvalues in the complex plane for
    the NN boundary condition, with \(N=5000\) lattice sites in total,
    \(L=1\), \(a=0.3\) and \(t=0.3\). Only the matched nonzero spectral
    parameters are used to generate the displayed eigenvalues. The solid curve represents a logarithmic-spiral fit to the spectral distribution.}
    \label{fig:NN-spectrum-spiral}
\end{figure}

As shown in Fig.~\ref{fig:NN-spectrum-spiral}, the resulting
eigenvalues are well described by a single logarithmic spiral, with
nearly all points lying close to the fitted curve. Notably, the
parameters used in the figure satisfy \(t=a\) and therefore lie
outside the controlled short-time regime \(t\ll a\), suggesting that
the spiral structure may persist beyond the strict short-time limit. This agreement provides numerical support for the conjecture above. Even if the
logarithmic-spiral relation does not hold exactly, the result shows that
the spectrum of \(T_{A_0B_t}\) is not distributed arbitrarily in the
complex plane but instead exhibits a clear underlying structure that
deserves further investigation.

\subsection{Complementary Regions}

We now investigate how the R\'enyi entropies change when
one of the two subregions is replaced by its complement.
For a pure initial state, this replacement is related to
the partial transpose of the reduced spacetime density
matrix through Eq.~\eqref{eq:partial_transpose}.
We examine the consequences of this relation on a strip
and a circle.

\begin{figure}[t]
	\centering
	\hspace{-0.44cm}
	\includegraphics[width=0.93\columnwidth]{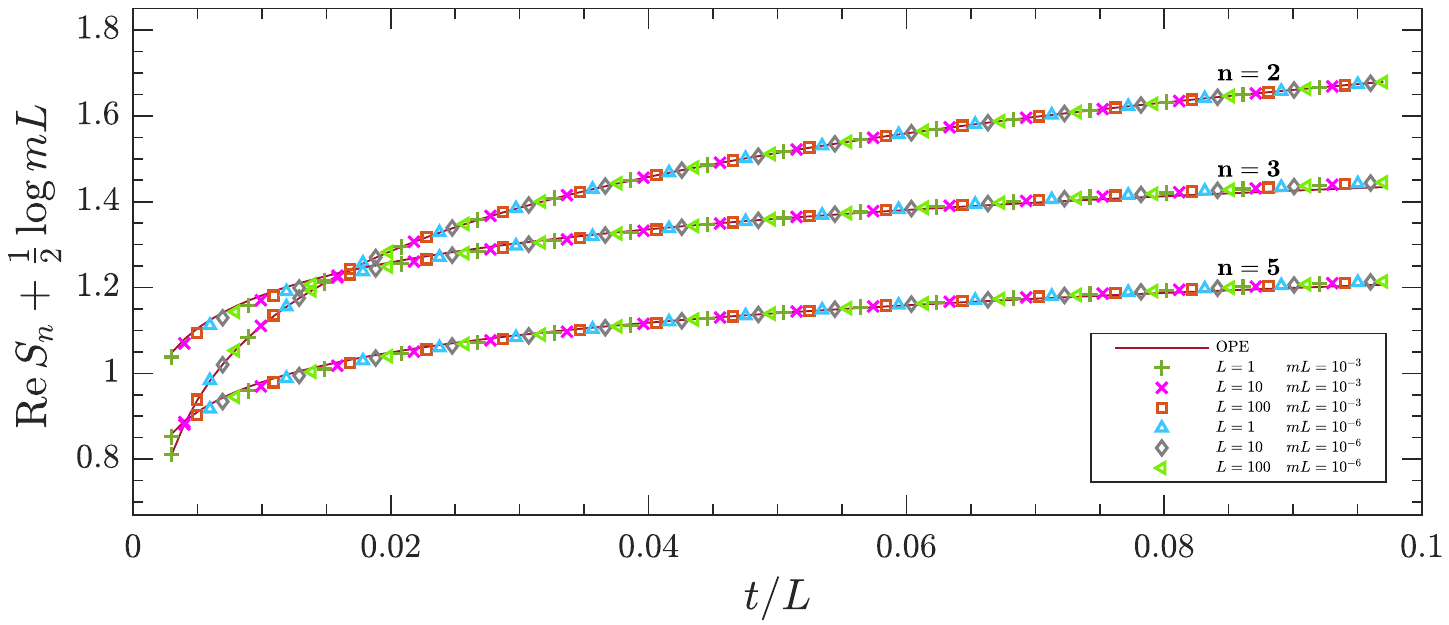}
    \caption{R\'enyi entropies for the NN boundary condition as functions of \(t/L\), with \(N=5000\) lattice sites in total and \(a/L=0.3\). An additive shift is applied to the real part to remove the universal divergent term.}
    \label{fig:NN_OPE}
\end{figure}

Let us first consider a strip of length \(L\) with the NN
boundary condition and take \(A_0\) and \(A_t\) to be the same spatial
interval \([0,a]\) on the two time slices.
The corresponding replica moment involves two
same-oriented twist operators, for which no closed-form
correlator is currently known. However, its short-time
behavior can be obtained from the composite-twist OPE
detailed in Appendix~\ref{app:nn-same-region-ope-limit}.
Specifically, the OPE predicts
\begin{equation}
	S_{n,\mathrm{NN}}
	=
	c_{n,\mathrm{NN}}
	+
	\kappa_n
	\log\frac{t}{\epsilon_{\mathrm{uv}}}
	-
	\frac{\mathrm{i}\pi}{2}\kappa_n
	+
	o(1),
\end{equation}
where \(c_{n,\mathrm{NN}}\) is time-independent,
\(\kappa_n=(n+1)/(12n)\) for odd \(n\), and
\(\kappa_n=(n^2+2)/[12n(n-1)]\) for even \(n\). The imaginary part is
numerically less stable in the short-time regime, so we restrict the
comparison to the real part. Fig.~\ref{fig:NN_OPE} shows good agreement
between the lattice results and the OPE prediction for the real part.

\begin{figure}[b]
	\centering
	\hspace{-0.527cm}
	\includegraphics[width=0.9265\columnwidth]{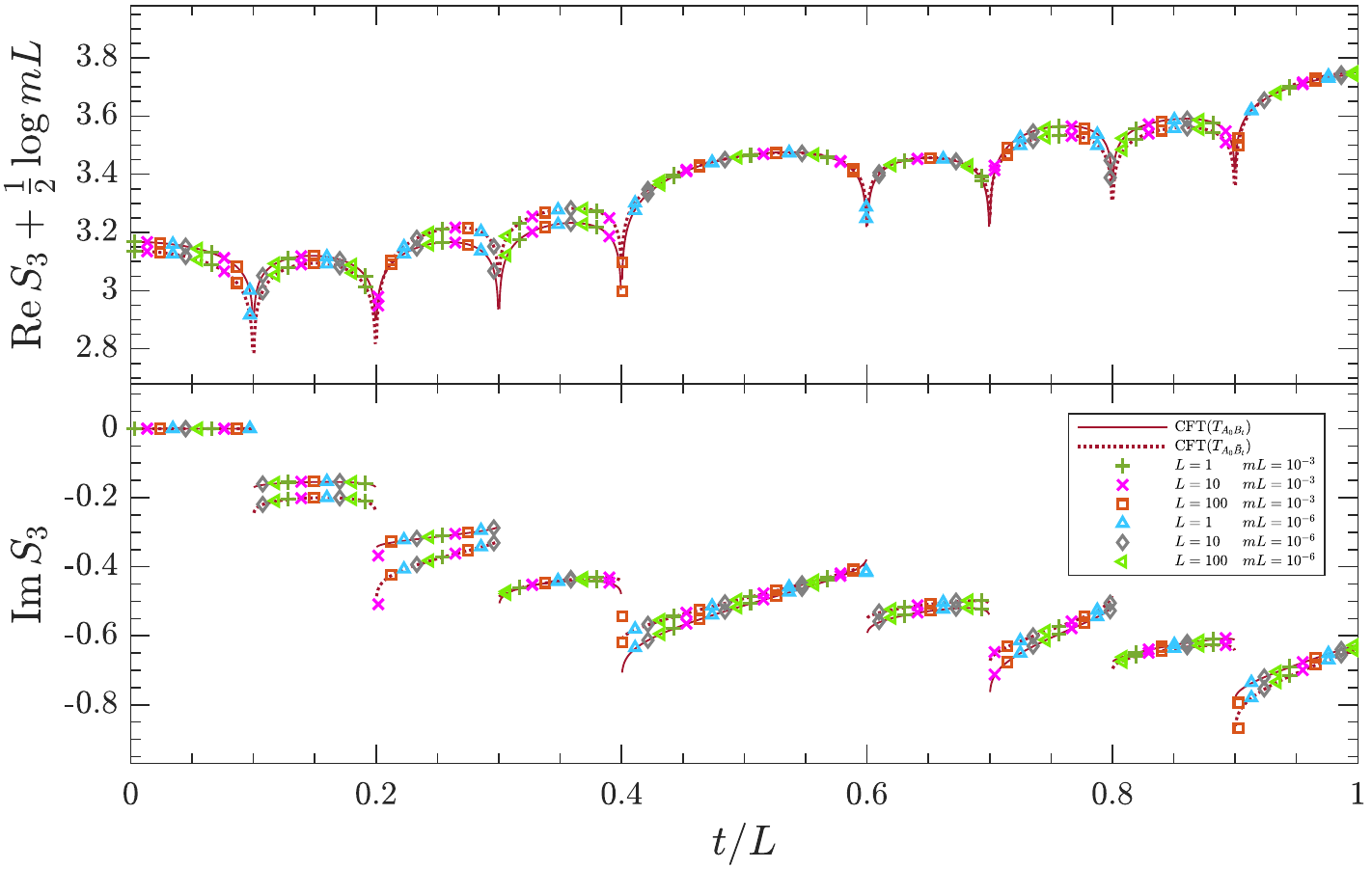}
    \caption{R\'enyi entropies for the periodic boundary condition as
    functions of \(t/L\), with \(N=5000\) lattice sites in total and
    \((a,b,c,d)/L=(0.2,0.7,0.4,0.8)\). An additive shift is applied to the real part to remove the universal divergent term.}
    \label{fig:Periodic_negativity}
\end{figure}

We next consider two intervals \(A_0=[a,b]\) and
\(B_t=[c,d]\) on a circle of circumference \(L\),
and let \(\bar B_t\) denote the complement of \(B_t\). The correlation function representing
\(\operatorname{tr}(T_{A_0B_t}^{\,n})\), whose explicit form is given in
the Supplemental Material of \cite{Wang:2026hxj}, can be obtained by
mapping the infinite-line four-point function underlying
Eq.~\eqref{eq:infinite-line-renyi} to the cylinder. The moment
\(\operatorname{tr}(T_{A_0\bar B_t}^{\,n})\) instead involves
\(\langle\sigma_n\widetilde{\sigma}_n
\widetilde{\sigma}_n\sigma_n\rangle\), which would ordinarily require the
four-point function studied in the replica formulation of entanglement
negativity \cite{Calabrese:2012nk}. In the present configuration, however, the twist operators at \(c\) and \(d\) are inserted at the same time and therefore commute, so the result for
\(\operatorname{tr}(T_{A_0\bar B_t}^{\,n})\) follows directly from that
for \(\operatorname{tr}(T_{A_0B_t}^{\,n})\) by interchanging \(c\) and
\(d\).
Since \(\sigma_2=\widetilde{\sigma}_2\), the two configurations give
the same R\'enyi entropy \(S_2\). We therefore compare their
R\'enyi entropies \(S_3\) in Fig.~\ref{fig:Periodic_negativity}.
The lattice and continuum results are in good agreement.
The imaginary part of the timelike R\'enyi entropy vanishes at early
times in both configurations, even though the regions are causally
connected. In this regime, all four twist-operator insertions are
pairwise spacelike, so the same argument used above for the
infinite-line geometry applies without modification.

\subsection{Late-Time Factorization}
It was conjectured in \cite{Milekhin:2025ycm} that, for ergodic
systems, the spacetime density matrix factorizes at large time
separations,
\begin{equation}
	T_{A_0B_t}
	\longrightarrow
	\rho_{A_0}\otimes\rho_{B_t},
	\qquad t\to\infty.
\end{equation}
Here we examine this factorization in several settings without assuming
ergodicity.

For the noncompact massive real scalar field on the infinite line,
\(T_{A_0B_t}\) factorizes at late times in both the vacuum and thermal
states. Since both states are stationary, the equal-time diagonal
blocks in Eq.~\eqref{eq:ordered-two-time-covariance-entries} are
independent of the time separation, while the unequal-time
correlations in the off-diagonal blocks decay as \(1/\sqrt{t}\), as
expected for a massive scalar field. The covariance matrix therefore
becomes block diagonal in the late-time limit. As shown in
Section~\ref{sec:covariance-matrix-formulation}, this block decomposition
implies that \(T_{A_0B_t}\) factorizes into
\(\rho_{A_0}\otimes\rho_{B_t}\).

The noncompact massless theory behaves differently and does not exhibit
late-time additivity of the R\'enyi entropies in the geometries
considered here. Its failure to factorize on the infinite line is
somewhat surprising, since there are no boundary recurrences.
For the configurations shown in the left panel of
Fig.~\ref{fig:infinite-line-renyi-combined} and in
Fig.~\ref{fig:Infinite_line_thermal}, the analytic results show that,
up to time-independent terms, the real part of the R\'enyi entropy
grows asymptotically as \(\frac{1}{2}\log\log t\) in the vacuum and as
\(\frac{1}{2}\log t\) in the thermal state.
The origin of this behavior is somewhat subtle and appears to lie in
the infrared structure of the noncompact massless scalar, particularly
in the noncommutativity of the decompactification and late-time
small-cross-ratio limits \cite{Calabrese:2009ez}.
Taking the decompactification limit first, as in our analytic
calculations, leads to unbounded growth of the real part rather
than late-time additivity, consistent with our lattice results.
Taking the small-cross-ratio limit at finite compactification
radius before decompactification, by contrast, does not lead
to such late-time growth.

\section{Timelike Entanglement in Excited States}
\label{sec:excited-state-entanglement}

So far, we have focused primarily on the vacuum state. The
covariance-matrix method, however, applies more generally
to any Gaussian state. In this section, we focus
on thermal states.

\subsection{Thermal States on the Infinite Line}

For a thermal state, let \(A_0=[a,b]\) and \(B_t=[c,d]\) be intervals on
the infinite line. Using the results of
\cite{Calabrese:2009ez,Calabrese:2004eu}, we find that
the R\'enyi entropy takes the same form as
Eq.~\eqref{eq:infinite-line-renyi}, with only the vacuum cross ratios and
kinematic factors replaced by their thermal counterparts, as detailed in
Appendix~\ref{app:infinite-line-twist-correlator}.
Fig.~\ref{fig:Infinite_line_thermal} shows good agreement between the
lattice and continuum results. As in the vacuum state, the imaginary
part of the entropy vanishes when \(A_0\) and \(B_t\) are causally
disconnected, while both the real and imaginary parts change sharply
whenever a pair of endpoints becomes null separated.

\begin{figure}[b]
	\centering
	\hspace{-0.63cm}
	\includegraphics[width=0.9444\columnwidth]
	{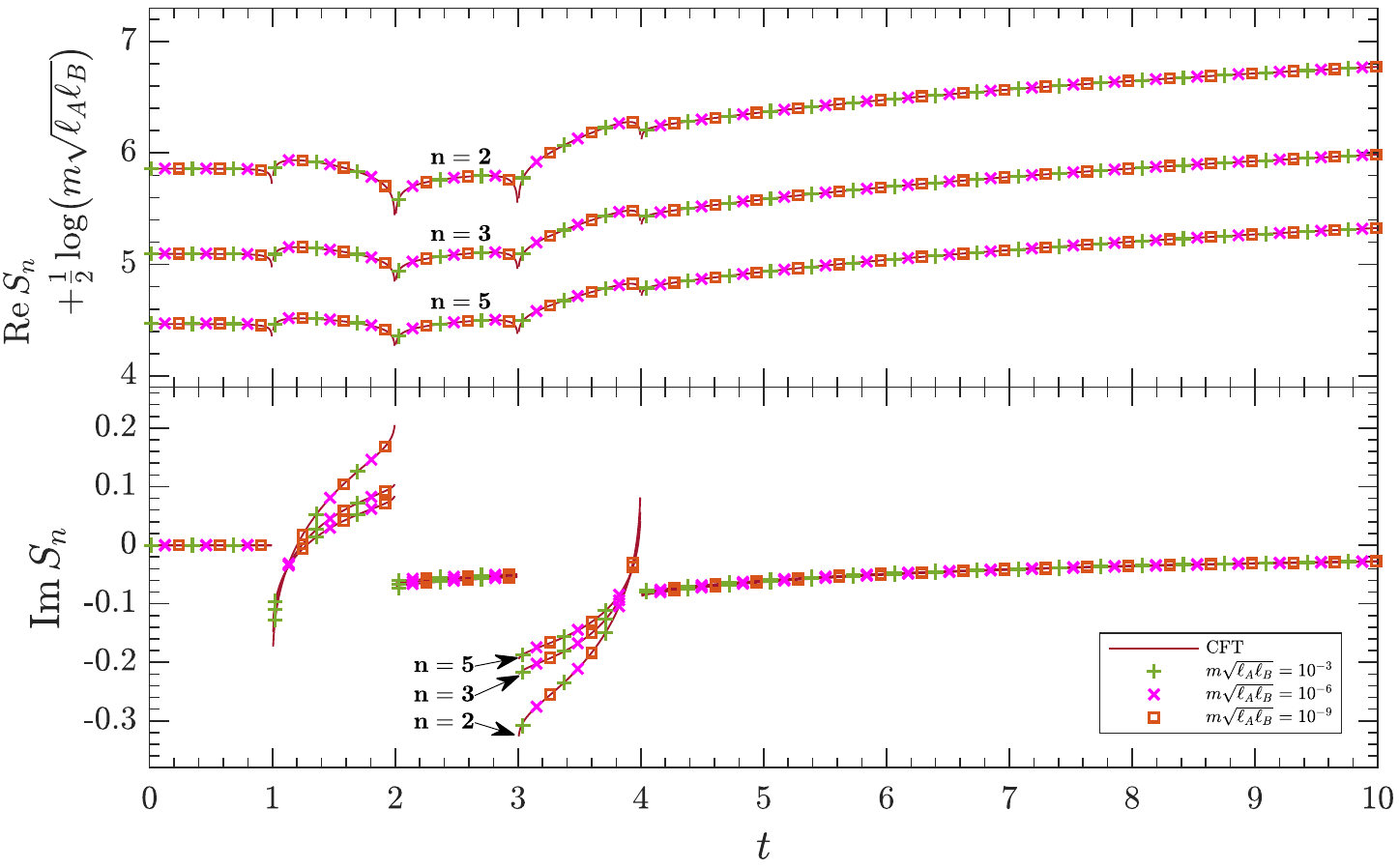}
	\caption{R\'enyi entropies for the infinite-line geometry, with lattice spacing
	\(\epsilon=10^{-3}\), inverse temperature
	\(\beta=1/T=1\), and
	\((a,b,c,d)=(0,1,2,4)\). An additive shift is applied to
	the real part to remove the universal divergent term.}
	\label{fig:Infinite_line_thermal}
\end{figure}

\subsection{High-Temperature Limit}

\subsubsection{High-Temperature Limit on a Strip}

\begin{figure*}[t]
	\centering
	
	\begin{minipage}[t]{\columnwidth}
		\centering
		\makebox[\linewidth][c]{%
			\hspace*{-0.20cm}%
			\includegraphics[width=0.92\linewidth]
			{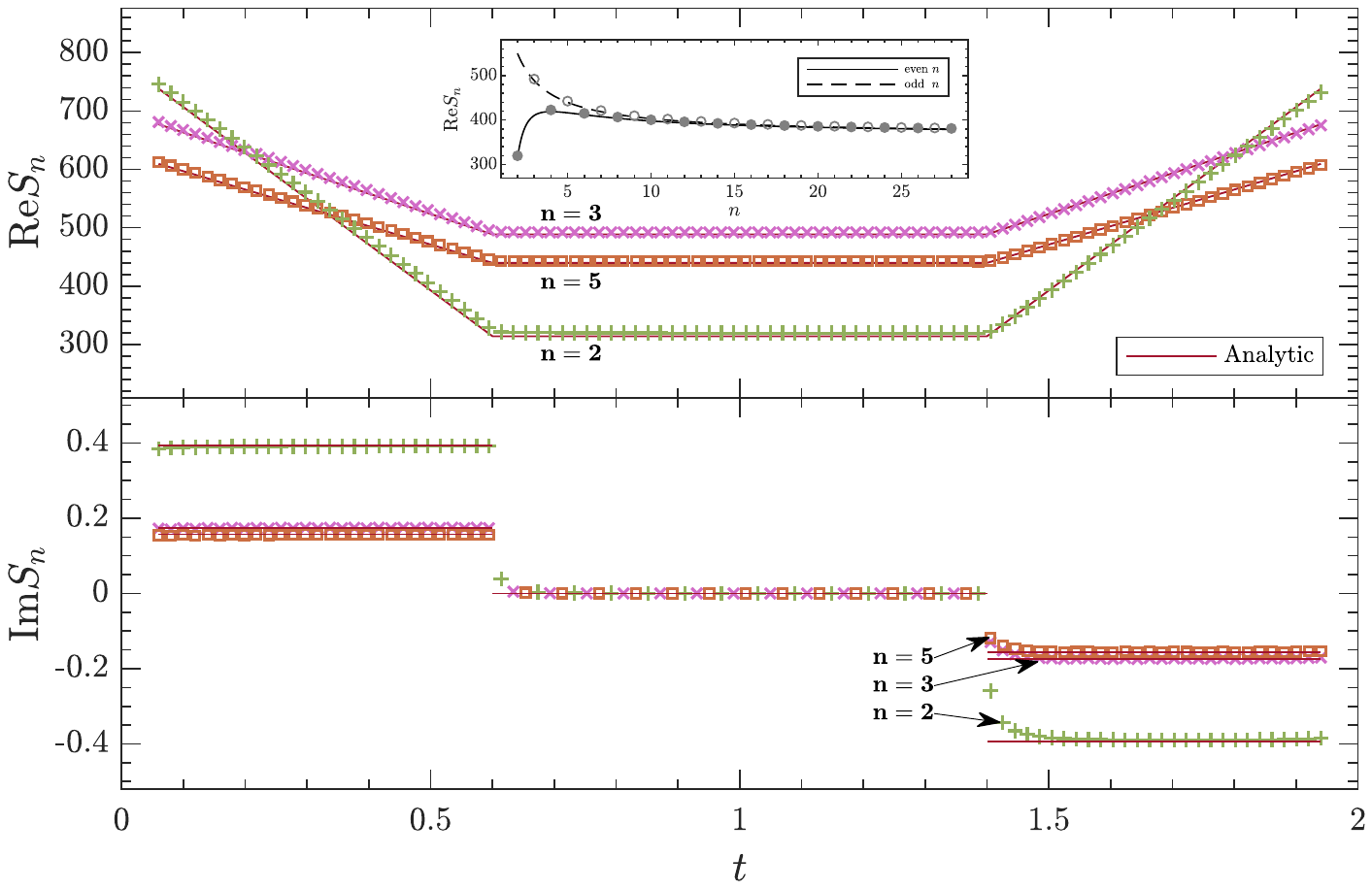}%
			\hspace*{0.20cm}%
		}
		
		\vspace{2mm}
	\end{minipage}
	\hfill
	\begin{minipage}[t]{\columnwidth}
		\centering
		\makebox[\linewidth][c]{%
			\hspace*{-0.15cm}%
			\includegraphics[width=0.913\linewidth]
			{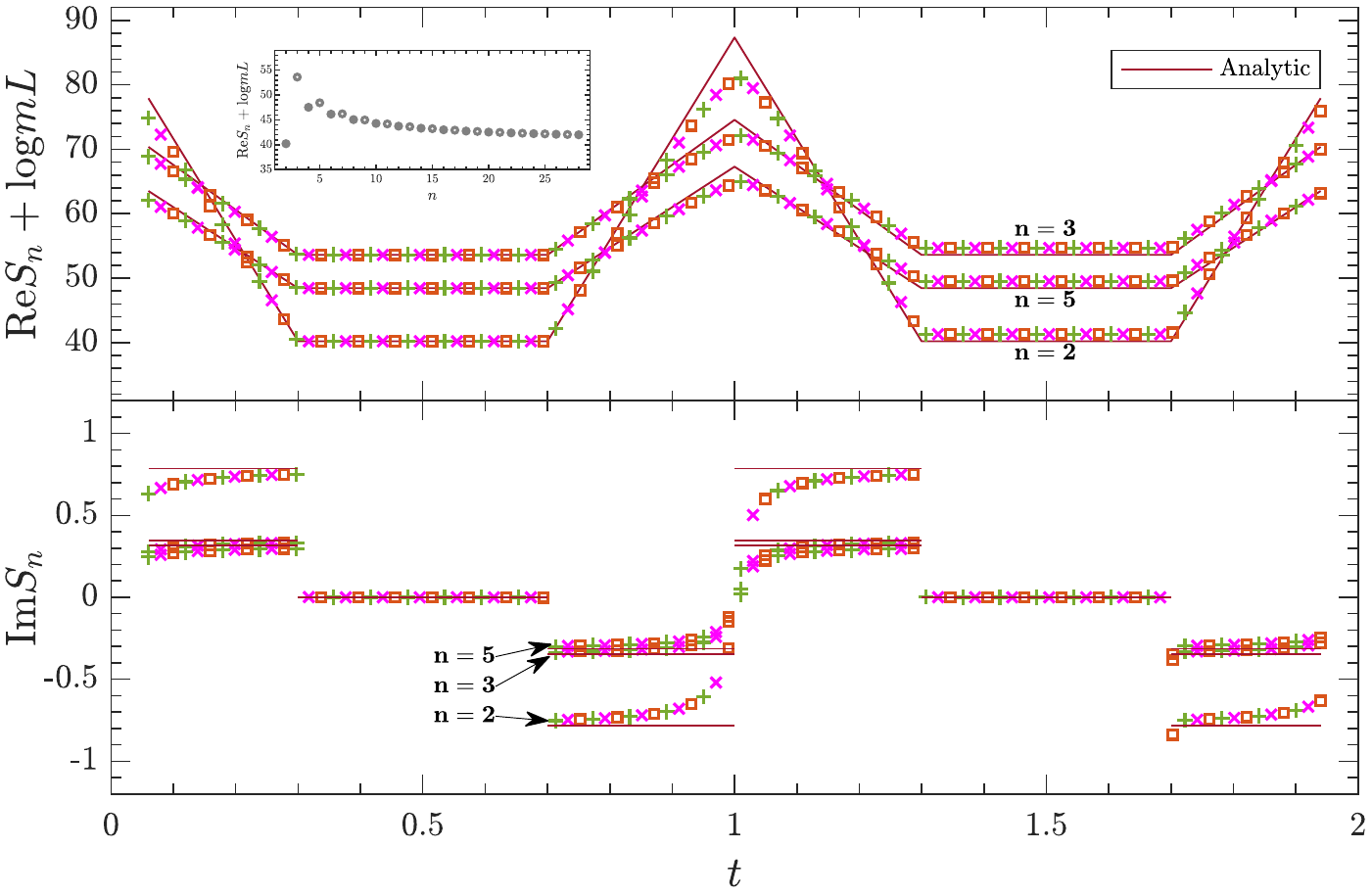}%
			\hspace*{0.15cm}%
		}
		
		\vspace{2mm}
	\end{minipage}
	
    \caption{R\'enyi entropies for thermal states with
    \(N=5000\) lattice sites in total, \(L=1\), and \(a=0.3\).
    The left panel corresponds to the DD boundary condition with
    inverse temperature \(\beta=1/T=0.001\), while the right panel
    corresponds to the periodic boundary condition with
    \(\beta=1/T=0.01\). An additive shift of \(\log mL\) is applied to the real part to remove the universal divergent term in the right panel. The insets show the \(n\)-dependence of the plateau value of
    \(\operatorname{Re}S_n\) (\(+\log mL\) in the right panel).}
    \label{fig:DD_PBC_thermal}
\end{figure*}

We now consider the intervals \(A_0=[0,a]\) and \(B_t=[a,L]\)
on a strip of length \(L\). For the massless scalar field with DD boundary condition, it was shown in \cite{Wang:2026hxj} that, for any centered
Gaussian state,  \(\operatorname{tr}(T_{A_0B_t}^{\,n})>0\)
for every positive integer \(n\) in the window
\(2a<t<2L-2a\). The corresponding R\'enyi entropies are therefore real in
this window, as confirmed by our lattice calculations for
thermal, squeezed vacuum, and squeezed thermal states.
For the high-temperature thermal state shown in the left
panel of Fig.~\ref{fig:DD_PBC_thermal}, the real part is
approximately piecewise linear in time and develops a
plateau over the same window. 
The plateau values are all positive but do not obey
the monotonicity relation \(S_{n+1}\leq S_n\)
satisfied by spacelike R\'enyi entropies.

To understand this behavior, we consider the thermal
state of the massless scalar field with DD boundary
conditions and assume \(a<L/2\). The replica moment is given by
\begin{equation}
    \operatorname{tr}(T_{A_0B_t}^{\,n})
    =
    \left\langle
        \sigma_n(a,0)\widetilde{\sigma}_n(a,t)
    \right\rangle_{\beta,\mathrm{DD}}.
    \label{eq:dd-two-point}
\end{equation}
Although no closed-form expression for this correlator
is known at arbitrary temperature, its leading contribution
can be obtained analytically in the high-temperature regime.
Using the doubling trick, we express the strip two-point
function as a chiral four-point function on a torus.
After Lorentzian continuation, the two unfolded replica
cuts have spatial projections \([-a,a]\) and
\([a-t,2L-a-t]\), with all coordinates understood
modulo \(2L\). For \(0<t<2L\), their overlap has length
\(\ell_{\mathrm{DD}}(t)=\min\{t,2a,2L-t\}\).
In the spatial propagation channel, we cut the torus
through the untwisted region outside both replica cuts.
In the high-temperature limit, retaining only the lowest
conformal weight contributions reduces the torus correlator
to a cylinder correlator. Here we neglect possible corrections
from the continuous momentum spectrum.
Mapping the resulting cylinder to the complex plane
allows us to use the OPE of two chiral twist fields
carrying the same cyclic permutation \(g=(1,2,\ldots,n)\).
The four-point function thus reduces to a three-point
function involving the composite twist field
\(\sigma_{g^2}\).
The corresponding chiral conformal weights are
\(h_g=\frac{1}{24}(n-\frac{1}{n})\), while
\(h_{g^2}=\frac{1}{24}(n-\frac{1}{n})\) for odd \(n\)
and \(h_{g^2}=\frac{1}{24}(n-\frac{4}{n})\) for even \(n\)
\cite{Calabrese:2012nk}.
The details of the derivation are given in
Appendix~\ref{app:Dirichlet-Strip}.
Away from the twist-field collisions, the real part
of the R\'enyi entropy in the high-temperature limit
is given, up to a time-independent but possibly
\(n\)-dependent additive term, by
\begin{equation}
    \operatorname{Re}S_n
    \simeq
    \begin{cases}
        \displaystyle
        \frac{\pi(n+1)[2L-\ell_{\mathrm{DD}}(t)]}{12n\beta},
        & n\ \mathrm{odd},
        \\[12pt]
        \displaystyle
        \frac{\pi[2(n^2-1)L-(n^2+2)\ell_{\mathrm{DD}}(t)]}
        {12n(n-1)\beta},
        & n\ \mathrm{even}.
    \end{cases}
    \label{eq:DD-high-temperature-renyi}
\end{equation}
The imaginary part vanishes in the intermediate interval
\(2a<t<2L-2a\) and approaches two plateaus of equal
magnitude and opposite sign in the regions \(0<t<2a\)
and \(2L-2a<t<2L\).
The plateau values are given by
\begin{equation}
    \operatorname{Im}S_n
    \simeq
    \pm
    \begin{cases}
        \displaystyle
        \frac{\pi(n+1)}{24n},
        & n\ \mathrm{odd},
        \\[12pt]
        \displaystyle
        \frac{\pi(n^2+2)}{24n(n-1)},
        & n\ \mathrm{even},
    \end{cases}
    \label{eq:DD-high-temperature-imaginary-renyi}
\end{equation}
where the positive and negative signs correspond to
the earlier and later plateaus, respectively.
Both the real and imaginary parts are periodic in time
with period \(2L\).

These high-temperature predictions agree well with
the lattice results shown in the left panel of
Fig.~\ref{fig:DD_PBC_thermal}.
Although Eq.~\eqref{eq:DD-high-temperature-renyi}
admits a time-independent additive term that may
depend on \(n\), the analytic curves in the left panel
of Fig.~\ref{fig:DD_PBC_thermal} are plotted directly
from this expression without any additional shift.
The piecewise linear behavior of \(\operatorname{Re}S_n\)
has a simple geometric interpretation: the overlap
length increases linearly for \(0<t<2a\), remains
constant for \(2a<t<2L-2a\), and decreases linearly
for \(2L-2a<t<2L\).
The piecewise constant behavior of \(\operatorname{Im}S_n\),
on the other hand, arises from the phases acquired by
the leading OPE contribution under Lorentzian continuation.
The above expressions further imply the relation
\begin{equation}
    \operatorname{Im}S_n
    \simeq
    -\frac{\beta}{2}
    \frac{\mathrm{d}}{\mathrm{d}t}\operatorname{Re}S_n,
    \label{eq:high-temperature-real-imag-relation}
\end{equation}
away from the twist-field collisions.
Both the slopes of the real part and the nonzero
plateau values of the imaginary part are thus governed
by the same conformal exponent \(\alpha_n=2h_g-h_{g^2}\),
with their even--odd dependence originating from the
conformal weight of the composite twist field.

\subsubsection{High-Temperature Limit on a Circle}

We next consider a thermal state of the massless scalar
field on a circle of circumference \(L\), with the same
intervals \(A_0=[0,a]\) and \(B_t=[a,L]\).
The replica moment is given by
\begin{equation}
    \operatorname{tr}(T_{A_0B_t}^{\,n})
    =
    \left\langle
        \sigma_n(0,0)
        \widetilde{\sigma}_n(a,0)
        \sigma_n(a,t)
        \widetilde{\sigma}_n(L,t)
    \right\rangle_{\beta,\mathrm{PBC}}.
    \label{eq:pbc-four-point}
\end{equation}
Although no general closed-form expression is available
at arbitrary temperature, its leading high-temperature
behavior can be obtained using the method developed
in the preceding discussion.

Unlike in the DD case, the two chiral components
propagate on the original circle of circumference \(L\),
rather than on a doubled circle of circumference \(2L\).
By reflecting the spatial coordinate in one chiral sector,
the two sectors can be brought to the same replica-cut
configuration, with cuts extending along \([0,a]\) and
\([a-t,L-t]\).
For \(0<t<L\), their overlap has length
\(\ell_{\mathrm{PBC}}(t)=\min\{t,a,L-t\}\).
The calculation in each chiral sector then proceeds
as in the DD case, using the same lowest conformal
weight approximation and OPE channel.
Since the two chiral contributions have the same
Lorentzian prescriptions, their phases add.
The details are given in
Appendix~\ref{app:pbc-high-temperature}.
Away from the twist-field collisions, we obtain the
real part of the R\'enyi entropy, up to a time-independent
but possibly \(n\)-dependent additive term,
\begin{equation}
    \operatorname{Re}S_n
    \simeq
    \begin{cases}
        \displaystyle
        \frac{\pi(n+1)[L-\ell_{\mathrm{PBC}}(t)]}{6n\beta},
        & n\ \mathrm{odd},
        \\[12pt]
        \displaystyle
        \frac{\pi[(n^2-1)L-(n^2+2)\ell_{\mathrm{PBC}}(t)]}
        {6n(n-1)\beta},
        & n\ \mathrm{even}.
    \end{cases}
    \label{eq:PBC-high-temperature-renyi}
\end{equation}
The imaginary part vanishes in the interval
\(a<t<L-a\) and approaches two plateaus in the regions
\(0<t<a\) and \(L-a<t<L\), with values
\begin{equation}
    \operatorname{Im}S_n
    \simeq
    \pm
    \begin{cases}
        \displaystyle
        \frac{\pi(n+1)}{12n},
        & n\ \mathrm{odd},
        \\[12pt]
        \displaystyle
        \frac{\pi(n^2+2)}{12n(n-1)},
        & n\ \mathrm{even},
    \end{cases}
    \label{eq:PBC-high-temperature-imaginary-renyi}
\end{equation}
where the positive and negative signs correspond to
the earlier and later plateaus, respectively.
The predicted period is \(L\), half that of the DD case,
while the magnitudes of the nonzero imaginary plateaus
are twice as large.
The relation between the real and imaginary parts in
Eq.~\eqref{eq:high-temperature-real-imag-relation}
also holds for periodic boundary conditions.
More generally, within the same approximation
and up to a time-independent additive term in
the real part that may depend on \(n\), the
results for the two boundary conditions are related by
\begin{equation}
    S_n^{\mathrm{PBC}}(t;L,a,\beta)
    \simeq
    2S_n^{\mathrm{DD}}
    \left(t;\frac{L}{2},\frac{a}{2},\beta\right).
    \label{eq:PBC-DD-relation}
\end{equation}

The right panel of Fig.~\ref{fig:DD_PBC_thermal}
shows the corresponding lattice results for
\(\beta=0.01\), since the numerical calculations
with periodic boundary condition become less stable
at higher temperatures.
The high-temperature predictions again agree well
with the lattice results.
Unlike in the DD case, the analytic curves for the
real part are shifted by an \(n\)-dependent constant
to match the first plateau of the corresponding
lattice results.
The inset also exhibits distinct branches for even
and odd \(n\).
Since the \(n\)-dependence of the additive term is not
determined by the present derivation, only the lattice
results are shown in the inset.

\section{Possible Extensions of Logarithmic Negativity}
\label{sec:logarithmic-negativity}

So far, our study of timelike entanglement has focused primarily
on the R\'enyi and von Neumann entropies. It is natural to ask
whether other measures of entanglement can also be extended to
timelike-separated regions. One particularly interesting example
is entanglement negativity, a computable measure of mixed-state
entanglement widely studied in quantum information theory and
quantum field theory. It detects negative-partial-transpose (NPT)
entanglement, while its logarithmic version provides an upper
bound on distillable entanglement
\cite{Peres:1996dw,Horodecki:1996nc,Vidal:2002zz,Plenio:2005cwa}.
In quantum field theory, negativity admits a replica formulation
in terms of twist operators, which has been extensively used
to study mixed-state entanglement between adjacent or disjoint
spatial regions \cite{Calabrese:2012ew,Calabrese:2012nk}.

A further motivation comes from the fact that the partial
transpose, which underlies the definition of entanglement
negativity, has already played an important role in our
preceding discussions, particularly in relating the replica
moments of reduced spacetime density matrices for complementary
regions in Eq.~\eqref{eq:partial_transpose}.
This connection motivates us to explore possible extensions
of logarithmic negativity to timelike-separated regions.
In this section, we consider two candidate definitions and
investigate their mathematical properties and numerical behavior.
As with timelike entanglement entropy itself, the physical
interpretation of these quantities remains an open question,
which we leave for future investigation.

\subsection{Spacelike Negativity}
\label{subsec:spacelike-negativity}

We first consider the case in which \(A_0\) and \(B_t\) are mutually
spacelike separated, so that both regions can be placed on a common
achronal Cauchy surface. By the definition in
Eq.~\eqref{eq:reduced-spacetime-density-matrix-correlator},
\(T_{A_0B_t}\) then reproduces the same correlation functions as an
ordinary reduced density matrix on this surface and has unit trace. Following the argument in the Supplemental Material of \cite{Wang:2026hxj}, one can further show that
\(T_{A_0B_t}\) is Hermitian and positive semidefinite. These properties ensure that \(T_{A_0B_t}\) can be treated as an ordinary reduced density matrix. The negativity is therefore defined in the standard way as
\begin{equation}
    \mathcal N(A_0:B_t)
    :=
    \frac{
        \left\lVert T_{A_0B_t}^{T_{B_t}}\right\rVert_1-1
    }{2}.
    \label{eq:spacelike-negativity}
\end{equation}
The logarithmic negativity is then defined as
\begin{equation}
    \mathcal E(A_0:B_t)
    :=
    \log
    \left\lVert T_{A_0B_t}^{T_{B_t}}\right\rVert_1,
    \label{eq:spacelike-log-negativity}
\end{equation}
where the superscript \(T_{B_t}\) denotes the partial transpose
with respect to the \(B_t\) factor, and
\(\lVert X\rVert_1:=\operatorname{tr}\sqrt{X^\dagger X}\)
is the trace norm. 
Since partial transposition preserves Hermiticity and trace,
\(T_{A_0B_t}^{T_{B_t}}\) is Hermitian and has unit trace. Its
singular values therefore coincide with the moduli of its eigenvalues,
and the excess of its trace norm over unity is twice the total absolute
weight of the negative eigenvalues. This is precisely the usual
spectral characterization of spacelike negativity. Accordingly, the
trace-norm and eigenvalue-modulus expressions are equivalent in the
spacelike-separated regime. The possible breakdown of this equivalence
when \(A_0\) and \(B_t\) become causally connected motivates the
timelike extensions considered next.

\begin{figure*}[t]
	\centering
	
	\begin{minipage}[t]{\columnwidth}
		\centering
		\makebox[\linewidth][c]{%
			\hspace*{-0.24cm}%
			\includegraphics[width=0.94\columnwidth]{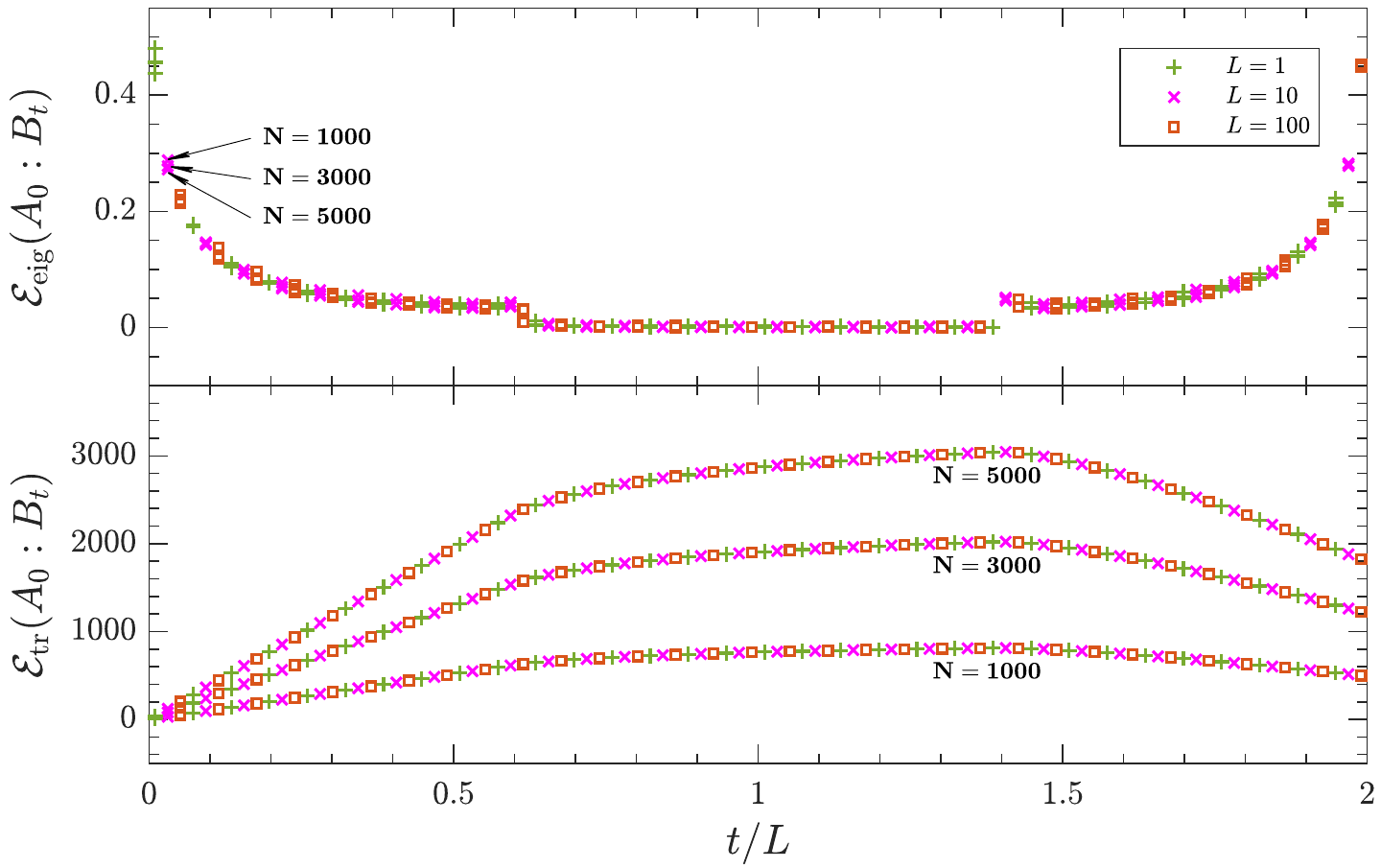}
			\hspace*{0.24cm}%
		}
		
		\vspace{2mm}
	\end{minipage}
	\hfill
	\begin{minipage}[t]{\columnwidth}
		\centering
		\makebox[\linewidth][c]{%
			\hspace*{-0.23cm}%
			\includegraphics[width=0.94\columnwidth]{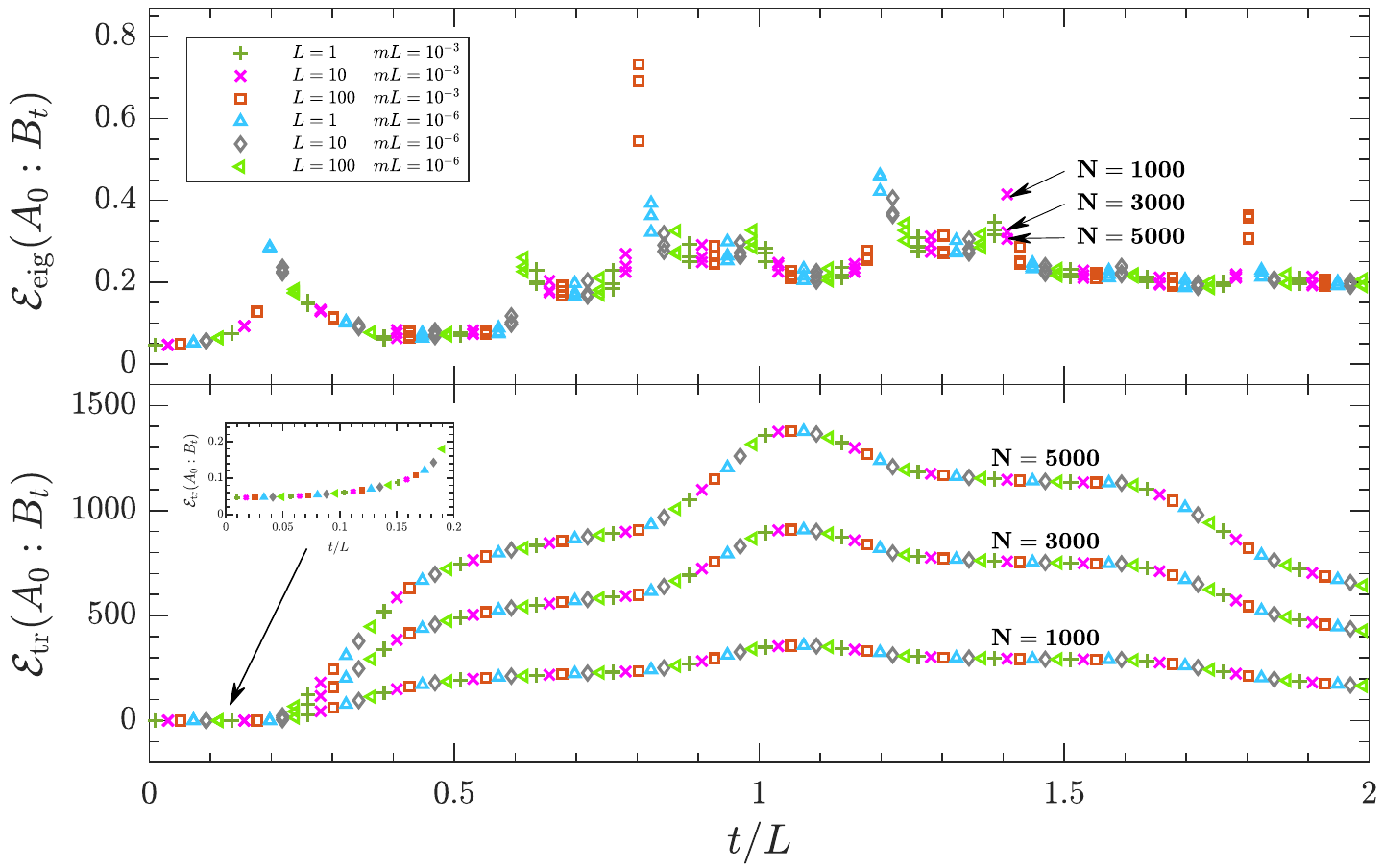}
			\hspace*{0.23cm}%
		}
		
		\vspace{2mm}
	\end{minipage}
	
    \caption{The timelike-negativity candidates
    \(\mathcal E_{\mathrm{eig}}\) and \(\mathcal E_{\mathrm{tr}}\) as
    functions of \(t/L\). The left panel corresponds to the DD boundary
    condition with \(a/L=0.3\), while the right panel corresponds to the
    NN boundary condition with \((a,b,c,d)/L=(0.1,0.3,0.5,0.9)\).}
	\label{fig:timelike-negativity}
\end{figure*}

\subsection{Timelike Negativity}
\label{subsec:timelike-negativity}

Once \(A_0\) and \(B_t\) become causally connected,
\(T_{A_0B_t}\) and its partial transpose are generally non-Hermitian.
The two equivalent expressions for the spacelike logarithmic negativity
then give rise to two distinct timelike extensions. We define the
eigenvalue-modulus extension by
\begin{equation}
    \mathcal E_{\mathrm{eig}}(A_0:B_t)
    :=
    \log
    \sum_j
    \left|
        \lambda_j\!\left(T_{A_0B_t}^{T_{B_t}}\right)
    \right|,
    \label{eq:timelike-negativity-eigenvalue}
\end{equation}
and the trace-norm extension by
\begin{equation}
    \mathcal E_{\mathrm{tr}}(A_0:B_t)
    :=
    \log
    \left\lVert
        T_{A_0B_t}^{T_{B_t}}
    \right\rVert_1.
    \label{eq:timelike-negativity-trace-norm}
\end{equation}
Both definitions reduce to the standard logarithmic negativity when
\(A_0\) and \(B_t\) are spacelike separated. In the timelike regime,
however, the first quantity depends only on the eigenvalues of the
partially transposed spacetime density matrix, whereas the second
depends on its singular values.

The two candidates satisfy a general inequality. Since partial
transposition preserves the trace, we have
\begin{equation}
    1
    =
    \left|\operatorname{tr}\!\left(T_{A_0B_t}^{T_{B_t}}\right)\right|
    \leq
    \sum_j
    \left|
        \lambda_j\!\left(T_{A_0B_t}^{T_{B_t}}\right)
    \right|
    \leq
    \left\lVert T_{A_0B_t}^{T_{B_t}}\right\rVert_1.
    \label{eq:timelike-negativity-norm-inequality}
\end{equation}
The first inequality follows from the triangle inequality, while
the second follows from the standard inequality between the
absolute eigenvalue sum and the singular-value sum. Taking the
logarithm gives
\begin{equation}
    0
    \leq
    \mathcal E_{\mathrm{eig}}(A_0:B_t)
    \leq
    \mathcal E_{\mathrm{tr}}(A_0:B_t).
    \label{eq:timelike-negativity-bound}
\end{equation}
It is therefore natural to introduce the nonnegative difference
\(\Delta\mathcal E
:=\mathcal E_{\mathrm{tr}}-\mathcal E_{\mathrm{eig}}\geq0\).
If \(T_{A_0B_t}^{T_{B_t}}\) is normal, its singular values coincide
with the moduli of its eigenvalues, and hence
\(\mathcal E_{\mathrm{eig}}=\mathcal E_{\mathrm{tr}}\).
A positive \(\Delta\mathcal E\) therefore signals non-normality.
However, \(\Delta\mathcal E=0\) does not imply spacelike separation,
since the partial transpose associated with a timelike configuration
may also be normal. Neither candidate has yet been established as a
general entanglement monotone for timelike-separated regions.

The standard replica construction probes the ordinary moments of the
partially transposed spacetime density matrix, which in a conformal
field theory are represented by the corresponding Lorentzian
twist-operator correlators. In the spacelike regime, the spectrum is
real, and the usual continuation of the even replica sequence yields
the standard logarithmic negativity. In the timelike regime, however,
the eigenvalues are generally complex, so their phases remain present
even in the even replica moments. The usual even-to-one continuation
therefore does not directly reproduce the sum of the eigenvalue
moduli defining \(\mathcal E_{\mathrm{eig}}\). For a finite-dimensional
system, or after a finite-dimensional Hilbert-space truncation, the
eigenvalue spectrum and hence \(\mathcal E_{\mathrm{eig}}\) can still
be recovered in principle from a sufficiently complete set of integer
moments, but only through an indirect spectral reconstruction.
By contrast, \(\mathcal E_{\mathrm{tr}}\) depends on singular values
and is not determined by the ordinary replica moments; its replica
construction would instead require moments involving both the
partially transposed spacetime density matrix and its adjoint, leading
to a distinct doubled real-time replica problem.

\subsection{Numerical Results}

Both timelike-negativity candidates can be evaluated directly within
the Gaussian lattice construction. The eigenvalues and singular values
of \(T_{A_0B_t}^{T_{B_t}}\) are obtained as detailed in
Appendix~\ref{app:derived-operators}. Substituting them into
Eqs.~\eqref{eq:timelike-negativity-eigenvalue} and
\eqref{eq:timelike-negativity-trace-norm}, respectively, gives the two
timelike-negativity candidates.

We now consider a strip of length \(L\). For the DD boundary condition,
let \(A_0=[0,a]\) and \(B_t=[a,L]\). The resulting
\(\mathcal E_{\mathrm{eig}}\) and \(\mathcal E_{\mathrm{tr}}\) are
shown in the left panel of Fig.~\ref{fig:timelike-negativity}.
A notable feature is that \(\mathcal E_{\mathrm{eig}}\) vanishes
throughout the interval \(2a<t<2L-2a\). This follows from the fact that
all eigenvalues of \(T_{A_0B_t}^{T_{B_t}}\) are real and nonnegative
in this window~\cite{Wang:2026hxj}. Since partial transposition
preserves the trace, these eigenvalues sum to unity, and
Eq.~\eqref{eq:timelike-negativity-eigenvalue} immediately gives
\(\mathcal E_{\mathrm{eig}}=0\).
For the NN boundary condition, let \(A_0=[a,b]\) and \(B_t=[c,d]\) be
two disjoint intervals. The corresponding results are shown in the
right panel of Fig.~\ref{fig:timelike-negativity}. For \(t<c-b\), the
two intervals are spacelike separated, and
\(\mathcal E_{\mathrm{eig}}=\mathcal E_{\mathrm{tr}}\), as expected.
Once \(t>c-b\), the two intervals become causally connected,
and the two candidates generally differ.

The two candidates exhibit markedly different continuum-limit
behaviors. As the lattice spacing decreases,
\(\mathcal E_{\mathrm{eig}}\) decreases slowly and appears to approach
a finite limit, whereas \(\mathcal E_{\mathrm{tr}}\) grows rapidly and
appears to diverge. The latter behavior is consistent with the
observation in \cite{Milekhin:2025ycm} that adjoint-based quantities
such as \(\operatorname{tr}(T T^\dagger)\) need not be well defined in
the continuum theory. Both candidates also exhibit a pronounced
light-cone structure, varying sharply whenever a pair of endpoints of
\(A_0\) and \(B_t\) becomes null separated. The analogous light-cone
structure of \(\mathcal E_{\mathrm{eig}}\) suggests that it may admit a
continuum characterization similar to that of Lorentzian
twist-operator correlators.

\section{Conclusion}
\label{sec:conclusion}

In this work, we have systematically studied timelike
entanglement in free bosonic Gaussian systems based on
reduced spacetime density matrices, extending the results
of our earlier work~\cite{Wang:2026hxj}.
For the vacuum state of coupled harmonic oscillators,
we derived explicit expressions for the spectrum,
R\'enyi entropies, and von Neumann entropy of the reduced
spacetime density matrix.
We further extended the covariance-matrix method to
subsystems at different times.
This approach requires only two-point functions,
reproduces the vacuum results in a simpler and more
efficient way, and applies to arbitrary centered Gaussian
states.
Within this framework, we established the consistency
between the lattice spacetime density matrix approach
and the continuum twist-operator approach, finding
agreement for both the real and imaginary parts of the
R\'enyi entropies on the infinite line, on finite strips,
and on a circle, in both vacuum and thermal states.

For the vacuum of the free real scalar field, the
covariance-matrix method allows us to study timelike
entanglement of finite subsystems on an infinite lattice,
a setting that is difficult to treat with the Gaussian
kernel method, as the latter requires integrating out
an infinite complement.
The resulting R\'enyi entropies agree with the continuum
predictions for both their real and imaginary parts.
We also found that the R\'enyi entropies remain real
in certain causally connected configurations, similar
to the behavior previously observed on a strip with
boundaries~\cite{Wang:2026hxj}.
We explained this behavior by relating the corresponding
spacetime density matrices to ordinary reduced density
matrices and their partial transposes on a common
Cauchy surface.
These examples further demonstrate that causal connection
between two subsystems is not sufficient for their
R\'enyi entropies to be complex.

We further studied the von Neumann entropy and the
entanglement spectrum in the short-time limit under
Neumann--Neumann boundary conditions.
For causally connected regions, \(T_{A_0B_t}\) is
generally non-Hermitian and its spectrum can be complex,
making its analysis considerably more difficult than
in the spacelike case.
Our numerical results show that the von Neumann entropy
agrees with the universal continuum prediction, while
the entanglement spectrum lies approximately on the
logarithmic spiral expected from the analytic continuation
of the spacelike spectrum.
This suggests that analytic continuation of spacelike
entanglement spectra may provide a useful starting point
for understanding the spectra of non-Hermitian spacetime
density matrices.
Entanglement spectra have found important applications
in the study of quantum many-body systems, quantum field
theories, and holographic states; see, e.g.,
\cite{li2008entanglement,Calabrese:2008iby,Yang:2015vkx,
Ruggiero:2016yjt,cho2017universal,Guo:2020roc,Bai:2022obp,
Yan:2021yzy,Guo:2023tys}.
Exploring the possible applications of entanglement
spectra in the timelike regime remains an interesting
direction for future research.

For thermal states on a Dirichlet strip and on a circle,
we derived analytic expressions for the high-temperature
R\'enyi entropies using the OPE of chiral twist fields in
the spatial propagation channel.
The real parts are piecewise linear in time, while the
imaginary parts are piecewise constant.
Both are governed by the same conformal exponent and
are related by
\(\operatorname{Im}S_n\simeq
-(\beta/2)\partial_t\operatorname{Re}S_n\).
Their even--odd dependence on \(n\) originates from the
conformal weight of the composite twist field.
These predictions agree well with the lattice results.
At \(t=0\), the reduced spacetime density matrix
coincides with the thermal density matrix of the
whole system. Extrapolating the high-temperature
expression for the real part to \(t=0\) reproduces
the leading thermal R\'enyi entropy of the system,
\(\pi(n+1)L/(6n\beta)\).
The timelike R\'enyi entropies, however, exhibit features
distinct from their spacelike counterparts: the plateau
values violate the monotonicity relation \(S_{n+1}\leq S_n\)
and exhibit a characteristic even--odd dependence on \(n\).
A similar even--odd structure was previously observed
in \cite{Gong:2025pnu}.
Here we have demonstrated these features analytically
and numerically, although the physical information
they encode remains an open question.

Existing studies of timelike entanglement have focused
primarily on timelike entanglement entropy.
If timelike entanglement is a meaningful notion, however,
it should extend to other entanglement measures as well.
In this work, we explored two possible timelike extensions
of logarithmic negativity, based on the eigenvalues and
singular values of the partially transposed spacetime
density matrix.
They coincide in the spacelike regime but generally differ
in the timelike regime, exhibiting distinct ultraviolet
behaviors.
Our numerical results suggest that the singular-value-based
definition may not be a suitable choice, as it appears
to diverge in the continuum limit, whereas the
eigenvalue-based definition appears to remain finite.
A consistent twist-operator formulation of the latter
remains to be developed.

\begin{acknowledgments}
This work was supported by the National Natural Science Foundation of China under Grant No.~12675068 and the Hubei Provincial Natural Science Foundation of China under Grant No.~2025AFB557. WZG also acknowledges support from the Seventh Young Faculty Development Program of Huazhong University of Science and Technology. The authors used ChatGPT to assist with code generation and check intermediate steps in the analytical derivations.
\end{acknowledgments}

\onecolumngrid
\appendix

\section{Complex Gaussian Integral}
\label{app:gaussian-integrals}

Let \(x\in\mathbb R^n\), \(y\in\mathbb R^m\),
\(A\in\mathbb C^{m\times m}\), \(B\in\mathbb C^{m\times n}\), and
\(C\in\mathbb C^{n\times n}\). Assume that \(A\) is symmetric and 
\(\operatorname{Re}A\) is positive definite, then
\begin{equation}
	\int_{\mathbb R^m}\mathrm d^m y\,
	\exp\!\left[
	-\frac12 y^T A y
	+y^T Bx
	-\frac12 x^T Cx
	\right]
	=
	\frac{(2\pi)^{m/2}}{\sqrt{\det A}}\,
	\exp\!\left[
	-\frac12 x^T
	\left(C-B^T A^{-1}B\right)x
	\right].
	\label{eq:complex-gaussian-integral}
\end{equation}
The branch of \( \sqrt{\det A} \) is chosen to recover the positive square root when \(A\) is real and positive definite.

\section{Propagator}
\label{app:oscillator-backward-propagator}

Using the real orthogonal matrix \(O\) from
Eq.~\eqref{eq:K-diagonalization}, we introduce the normal-mode variables
\(\widetilde Q=O^TQ\) and \(\widetilde P=O^TP\).  This canonical
transformation decomposes the Hamiltonian into \(N\) independent
harmonic oscillators, so that the propagator factorizes as
\begin{equation}
	\langle Q|U^\dagger|Q'\rangle
	=
	\prod_{\alpha=1}^{N}
	\left\langle
		\widetilde Q_\alpha
		\middle|
		e^{\mathrm{i}H_\alpha t}
		\middle|
		\widetilde Q'_\alpha
	\right\rangle,
	\qquad
	H_\alpha
	=
	\frac{1}{2}
	\left(
		\widetilde P_\alpha^2
		+
		\omega_\alpha^2\widetilde Q_\alpha^2
	\right).
	\label{eq:backward-propagator-normal-mode-factorization}
\end{equation}
Inserting a complete set of energy eigenstates and choosing the
corresponding wavefunctions to be real, we obtain
\begin{equation}
	\left\langle
		\widetilde Q_\alpha
		\middle|
		e^{\mathrm{i}H_\alpha t}
		\middle|
		\widetilde Q'_\alpha
	\right\rangle
	=
	\left(
		\frac{\omega_\alpha}{\pi}
	\right)^{1/2}
	e^{\mathrm{i}\omega_\alpha t/2}
	\exp\left[
		-\frac{\omega_\alpha}{2}
		\left(
			\widetilde Q_\alpha^2
			+
			\widetilde Q'_\alpha{}^2
		\right)
	\right]
    \times
	\sum_{k=0}^{\infty}
	\frac{e^{\mathrm{i}k\omega_\alpha t}}{2^k k!}
	H_k\!\left(
		\sqrt{\omega_\alpha}\widetilde Q_\alpha
	\right)
	H_k\!\left(
		\sqrt{\omega_\alpha}\widetilde Q'_\alpha
	\right),
\end{equation}
where \(H_k\) is the \(k\)-th Hermite polynomial.  The sum can be evaluated using Mehler's formula,
\begin{equation}
	\sum_{k=0}^{\infty}
	\frac{r^k}{2^k k!}H_k(u)H_k(v)
	=
	\frac{1}{\sqrt{1-r^2}}
	\exp\left[
		\frac{2ruv-r^2(u^2+v^2)}{1-r^2}
	\right],
	\qquad
	|r|<1.
\end{equation}
Setting \(r=e^{\mathrm{i}\omega_\alpha t}\),
\(u=\sqrt{\omega_\alpha}\widetilde Q_\alpha\), and
\(v=\sqrt{\omega_\alpha}\widetilde Q'_\alpha\), with
\(t\to t+\mathrm{i}0^+\), ensures convergence and defines the
real-time propagator as a distributional boundary value.  We obtain
\begin{equation}
	\left\langle
		\widetilde Q_\alpha
		\middle|
		e^{\mathrm{i}H_\alpha t}
		\middle|
		\widetilde Q'_\alpha
	\right\rangle
	=
	\left(
		\frac{\omega_\alpha}
		{-2\pi\mathrm{i}\sin(\omega_\alpha t)}
	\right)^{1/2}
	\exp\left[
		-\frac{\mathrm{i}\omega_\alpha}{2}
		\cot(\omega_\alpha t)
		\left(
			\widetilde Q_\alpha^2
			+
			\widetilde Q'_\alpha{}^2
		\right)
		+
		\frac{\mathrm{i}\omega_\alpha}
		{\sin(\omega_\alpha t)}
		\widetilde Q_\alpha\widetilde Q'_\alpha
	\right].
	\label{eq:single-mode-backward-propagator}
\end{equation}
Combining all normal modes and transforming back to the original
coordinates using the definitions of \(C\) and \(F\) in
Eqs.~\eqref{eq:C-definition} and \eqref{eq:F-definition}, we obtain
\begin{equation}
	\langle Q|U^\dagger|Q'\rangle
	=
	\left(
		\frac{\det F}{(-2\pi\mathrm{i})^N}
	\right)^{1/2}
	\exp\left[
		-\frac{\mathrm{i}}{2}Q^TCQ
		-\frac{\mathrm{i}}{2}Q'{}^TCQ'
		+\mathrm{i}Q'{}^TFQ
	\right].
	\label{eq:backward-propagator-derived}
\end{equation}

\twocolumngrid

\section{Adjoints, Partial Transposes, and Products}
\label{app:derived-operators}

The procedure developed in Section~\ref{sec:lattice-framework} for
obtaining the R\'enyi entropy, von Neumann entropy, and spectrum applies
more generally to any unit-trace operator completely specified by a
matrix element of the Gaussian form in
Eq.~\eqref{eq:reduced-T-kernel-matrix-form}. For each such operator, we
compute its matrix element and thereby determine the corresponding
quadratic matrix appearing in the exponent. Once this quadratic matrix
is determined, the derivation in
Eqs.~\eqref{eq:replica-kernel-product}--\eqref{eq:TAB-von-Neumann-spectrum}
proceeds in exactly the same way.

The procedure developed in
Section~\ref{sec:covariance-matrix-formulation} for obtaining the
R\'enyi entropy, von Neumann entropy, and spectrum also applies more
generally to any unit-trace operator completely specified by a
characteristic function of the Gaussian form in
Eq.~\eqref{eq:gaussian-two-time-characteristic-function}. For each such
operator, we compute its characteristic function and thereby determine
the corresponding covariance matrix. Once this covariance matrix is
determined, the derivation in
Eqs.~\eqref{eq:weyl-composition-law}--\eqref{eq:Covariance_vN}
proceeds in exactly the same way.

Thus, both formulations extend directly to other operators obtained
from \(T_{A_0B_t}\), requiring only their corresponding quadratic and
covariance matrices, respectively. We illustrate these extensions
below with several examples.

\subsection{Adjoint}

We first consider the adjoint \(T_{A_0B_t}^{\dagger}\). Its matrix
elements satisfy
\begin{equation}
	\begin{aligned}
	&\langle q_{A_0},q_{B_t}|
	T_{A_0B_t}^{\dagger}
	|q_{A_0}',q_{B_t}'\rangle
	\\
	&\hspace{5em}=
	\left[
	\langle q_{A_0}',q_{B_t}'|
	T_{A_0B_t}
	|q_{A_0},q_{B_t}\rangle
	\right]^{*}.
	\end{aligned}
\end{equation}
Let \(\Pi_{1}\) denote the permutation matrix that exchanges the bra and
ket coordinate blocks:
\begin{equation}
	\Pi_{1}
	=
	\begin{pmatrix}
		0 & 0 & \mathbb I_{\lvert A\rvert} & 0\\
		0 & 0 & 0 & \mathbb I_{\lvert B\rvert}\\
		\mathbb I_{\lvert A\rvert} & 0 & 0 & 0\\
		0 & \mathbb I_{\lvert B\rvert} & 0 & 0
	\end{pmatrix}.
\end{equation}
The corresponding quadratic matrix is therefore
\begin{equation}
	\mathbb M_{1}
	=
	\Pi_{1}^{T}
	\mathbb M^{*}
	\Pi_{1}.
\end{equation}
For the characteristic function, we have
\begin{equation}
	\chi_{1}(\eta)
	:=
	\operatorname{tr}\!\Bigl[
	T_{A_0B_t}^{\dagger}W(\eta)
	\Bigr]
	=
	\operatorname{tr}\!\Bigl[
	T_{A_0B_t}W^{\dagger}(\eta)
	\Bigr]^{*}.
\end{equation}
Using \(W^{\dagger}(\eta)=W(-\eta)\), we obtain
\(\chi_{1}(\eta)=\chi(-\eta)^{*}\), and hence the corresponding
covariance matrix is
\begin{equation}
	\mathbb C_{1}
	=
	\mathbb C^{*}.
\end{equation}

\subsection{Partial Transpose}

We next consider the partial transpose
\(T_{A_0B_t}^{T_{B_t}}\). Its matrix elements are
\begin{equation}
	\begin{aligned}
	&\langle q_{A_0},q_{B_t}|
	T_{A_0B_t}^{T_{B_t}}
	|q_{A_0}',q_{B_t}'\rangle
	\\
	&\hspace{5em}=
	\langle q_{A_0},q_{B_t}'|
	T_{A_0B_t}
	|q_{A_0}',q_{B_t}\rangle .
	\end{aligned}
\end{equation}
Let \(\Pi_{2}\) denote the permutation matrix that exchanges the
\(B_t\) coordinate blocks between the bra and ket:
\begin{equation}
	\Pi_{2}
	=
	\begin{pmatrix}
		\mathbb I_{\lvert A\rvert} & 0 & 0 & 0\\
		0 & 0 & 0 & \mathbb I_{\lvert B\rvert}\\
		0 & 0 & \mathbb I_{\lvert A\rvert} & 0\\
		0 & \mathbb I_{\lvert B\rvert} & 0 & 0
	\end{pmatrix}.
\end{equation}
The corresponding quadratic matrix is therefore
\begin{equation}
	\mathbb M_{2}
	=
	\Pi_{2}^{T}
	\mathbb M
	\Pi_{2}.
\end{equation}
For the characteristic function, the self-adjointness of
partial transposition under the trace pairing gives
\begin{equation}
	\chi_{2}(\eta)
	:=
	\operatorname{tr}\!\Bigl[
	T_{A_0B_t}^{T_{B_t}}W(\eta)
	\Bigr]
	=
	\operatorname{tr}\!\Bigl[
	T_{A_0B_t}W^{T_{B_t}}(\eta)
	\Bigr].
\end{equation}
Partial transposition leaves \(Q_B\) unchanged and reverses the sign of
\(P_B\). Defining
\begin{equation}
	\Lambda_{2}
	:=
	\operatorname{diag}\!\left(
	\mathbb I_{\lvert A\rvert},
	\mathbb I_{\lvert A\rvert},
	\mathbb I_{\lvert B\rvert},
	-\mathbb I_{\lvert B\rvert}
	\right),
\end{equation}
we have
\(W^{T_{B_t}}(\eta)=W(\Lambda_{2}\eta)\) and hence
\(\chi_{2}(\eta)=\chi(\Lambda_{2}\eta)\). The corresponding covariance
matrix is therefore
\begin{equation}
	\mathbb C_{2}
	=
	\Lambda_{2}^{T}
	\mathbb C
	\Lambda_{2}.
\end{equation}

\subsection{Product}

Finally, we consider the product
\(\left(T_{A_0B_t}^{T_{B_t}}\right)^\dagger
T_{A_0B_t}^{T_{B_t}}\). In the kernel formulation, Gaussian
integration over the intermediate coordinates gives
\begin{equation}
	\begin{aligned}
	&\langle q_{A_0},q_{B_t}|
	\left(T_{A_0B_t}^{T_{B_t}}\right)^\dagger
	T_{A_0B_t}^{T_{B_t}}
	|q_{A_0}',q_{B_t}'\rangle
	\\
	&\hspace{8.5em}\propto
	\exp\left[
	-\frac{1}{2}
	\mathcal Q_{AB}^{T}
	\mathbb M_{3}
	\mathcal Q_{AB}
	\right].
	\end{aligned}
\end{equation}
Decomposing \(\mathbb M_{2}\) into the blocks
\(L'\), \(R'\), \(X'\), and \({X'}^T\) as in
Eq.~\eqref{eq:MAB-block-decomposition}, and defining
\(K':={L'}^*+L'\), we obtain
\begin{equation}
	\mathbb M_{3}
	=
	\begin{pmatrix}
		{R'}^*
		-
		{X'}^\dagger
		{K'}^{-1}
		{X'}^*
		&
		-
		{X'}^\dagger
		{K'}^{-1}
		X'
		\\
		-
		{X'}^T
		{K'}^{-1}
		{X'}^*
		&
		R'
		-
		{X'}^T
		{K'}^{-1}
		X'
	\end{pmatrix}.
\end{equation}
Let \(H_{3}\) denote the sum of the four blocks of
\(\mathbb M_{3}\). The trace of the product operator is then
\begin{equation}
	\tau
	=
	\left|\mathcal N_{A_0B_t}\right|^2
	\frac{(2\pi)^d}
	{
		\sqrt{
			\det K'\,
			\det H_{3}
		}
	}.
\end{equation}
For the characteristic function, applying the inverse Weyl
transform in Eq.~\eqref{eq:two-time-inverse-weyl-transform} to both
operators and using Eq.~\eqref{eq:weyl-composition-law} gives
\begin{equation}
	\chi_{3}(\eta)
	=
	\frac{1}{(2\pi)^d}
	\int
	\mathrm d^{2d}\zeta\,
	\chi_{2}(-\zeta)^{*}
	\chi_{2}(\eta-\zeta)
	\exp\left[
	-\frac{\mathrm i}{2}
	\zeta^{T}\mathbb J\eta
	\right].
\end{equation}
Evaluating the integral yields
\(\chi_{3}(\eta)
=\tau\exp[-\frac{1}{2}\eta^{T}\mathbb C_{3}\eta]\),
where the same trace factor can equivalently be written as
\(\tau=1/\sqrt{\det(\mathbb C_{2}+\mathbb C_{2}^{*})}\). The
corresponding covariance matrix is
\begin{equation}
	\mathbb C_{3}
	=
	\mathbb C_{2}
	-
	\left(
	\mathbb C_{2}
	+\frac{\mathrm i}{2}\mathbb J
	\right)
	\left(
	\mathbb C_{2}
	+\mathbb C_{2}^{*}
	\right)^{-1}
	\left(
	\mathbb C_{2}
	-\frac{\mathrm i}{2}\mathbb J
	\right).
\end{equation}
Since the product operator has trace \(\tau\), it must be divided by
\(\tau\) before the preceding spectral constructions can be applied.
This normalization changes only the overall prefactor, leaving the
quadratic and covariance matrices \(\mathbb M_{3}\) and
\(\mathbb C_{3}\) unchanged. Rescaling the resulting eigenvalues by
\(\tau\) then recovers the spectrum of the original product operator.
The positive square roots of these eigenvalues are precisely the
singular values of \(T_{A_0B_t}^{T_{B_t}}\).

\section{Twist-Operator Correlation Functions}
\label{app:twist-operator-correlation-functions}

\subsection{Infinite-Line Four-Point Function}
\label{app:infinite-line-twist-correlator}

To obtain the Lorentzian twist-operator four-point function for the
noncompact massless real scalar field in the vacuum on the infinite line,
we start from the corresponding Euclidean four-point function on the
plane. Global conformal invariance fixes the latter up to a scaling
function. Using the decompactification limit of the complex-scalar
result in \cite{Calabrese:2009ez}, we obtain the correlator for a single
real scalar by taking the square root. We then specialize to the
insertion configuration of interest and implement the
Schwinger--Keldysh continuation
\(\tau_1\to\epsilon_1\) and
\(\tau_2\to\mathrm{i}t+\epsilon_2\), with
\(\epsilon_1>\epsilon_2>0\). Equivalently, defining
\(\tau=\tau_1-\tau_2\), we take
\(\tau\to-\mathrm{i}t+(\epsilon_1-\epsilon_2)\) and subsequently send
\(\epsilon_1-\epsilon_2\to0^+\). Under this continuation, the two
independent Lorentzian infinite-line cross ratios are
\begin{equation}
	\begin{aligned}
		x
		&=
		\frac{
			(b-a)(d-c)
		}{
			(t+a-c+\mathrm{i}0^+)
			(t+b-d+\mathrm{i}0^+)
		},
		\\[0.6em]
		\bar x
		&=
		\frac{
			(b-a)(d-c)
		}{
			(t+c-a+\mathrm{i}0^+)
			(t+d-b+\mathrm{i}0^+)
		}.
	\end{aligned}
	\label{eq:infinite-line-lorentzian-cross-ratios}
\end{equation}
The corresponding components of the Lorentzian infinite-line kinematic
factor are
\begin{equation}
	\begin{aligned}
		R
		&=
		\frac{
			(t+a-c+\mathrm{i}0^+)
			(t+b-d+\mathrm{i}0^+)
		}{
			(b-a)(d-c)
			(t+a-d+\mathrm{i}0^+)
			(t+b-c+\mathrm{i}0^+)
		},
		\\[0.8em]
		\bar R
		&=
		\frac{
			(t+c-a+\mathrm{i}0^+)
			(t+d-b+\mathrm{i}0^+)
		}{
			(b-a)(d-c)
			(t+d-a+\mathrm{i}0^+)
			(t+c-b+\mathrm{i}0^+)
		}.
	\end{aligned}
	\label{eq:infinite-line-lorentzian-kinematic-components}
\end{equation}
To express the result compactly, we define
\(Q:=\epsilon_{\mathrm{uv}}^4R\bar R\) and
\(\Delta_n:=\frac{1}{12}(n-\frac{1}{n})\). Using the result of \cite{Calabrese:2009ez}, we write
\begin{equation}
	\mathcal I_\nu(x,\bar x)
	:=
	\frac{1}{2}
	\left[
		F_\nu(x)F_\nu(1-\bar x)
		+
		F_\nu(\bar x)F_\nu(1-x)
	\right],
\end{equation}
where \(F_\nu(z):={}_2F_1(\nu,1-\nu;1;z)\) and
\({}_2F_1(a,b;c;z)\) denotes the Gauss hypergeometric function. In terms
of these quantities, the Lorentzian twist-operator four-point function is
\begin{equation}
\begin{aligned}
	\left\langle
	\sigma_n(a,0)
	\widetilde{\sigma}_n(b,0)
	\sigma_n(c,t)
	\widetilde{\sigma}_n(d,t)
	\right\rangle_{\mathrm{line}}
	\\
	&\hspace{-7.6em}=
	\mathcal C_n Q^{\Delta_n}
	\left[
		\prod_{k=1}^{n-1}
		\mathcal I_{k/n}(x,\bar x)
	\right]^{-1/2},
\end{aligned}
\label{eq:infinite-line-lorentzian-four-point-twist}
\end{equation}
where \(\mathcal C_n\) is independent of the insertion points and the
time separation. Taking the logarithm then gives the corresponding
R\'enyi entropy,
\begin{equation}
	S_n
	=
	c_n
	-
	\frac{n+1}{12n}\log Q
	+
	\frac{1}{2(n-1)}
	\sum_{k=1}^{n-1}
	\log\mathcal I_{k/n}(x,\bar x),
	\label{eq:infinite-line-lorentzian-renyi}
\end{equation}
where \(c_n\) is a time-independent normalization constant.

To obtain the Lorentzian twist-operator four-point function for the
noncompact massless real scalar field in a thermal state on the infinite
line, we start from the Euclidean four-point function for the
noncompact real scalar field obtained above. We then map this Euclidean
correlator to a thermal cylinder of circumference \(\beta\)
\cite{Calabrese:2004eu} and specialize it to the insertion configuration
of interest. Finally, we implement the same Schwinger--Keldysh
continuation. Under this continuation, the thermal correlation function
and the corresponding R\'enyi entropy have the same form as in
Eqs.~\eqref{eq:infinite-line-lorentzian-four-point-twist} and
\eqref{eq:infinite-line-lorentzian-renyi}. The only modification is to
replace every factor \(u\) appearing in the vacuum cross ratios and
kinematic factors in
Eqs.~\eqref{eq:infinite-line-lorentzian-cross-ratios} and
\eqref{eq:infinite-line-lorentzian-kinematic-components} according to
\begin{equation}
u\longmapsto
\frac{\beta}{\pi}\sinh\!\left(\frac{\pi u}{\beta}\right).
\end{equation}
For example, the factor \((b-a)\) becomes
\((\beta/\pi)\sinh[\pi(b-a)/\beta]\).

\subsection{Strip Two-Point Function}
\label{app:strip-lorentzian-complementary}

The Lorentzian twist-operator two-point function for the noncompact
massless real scalar field in the vacuum on a finite segment with DD or
NN boundary conditions can be obtained by analytically continuing the
Euclidean result from \cite{Estienne:2023ekf}, as detailed in the
supplemental material of \cite{Wang:2026hxj}. Under this
continuation, the Lorentzian strip cross ratio is
\begin{equation}
	r
	=
	-
	\frac{
		\sin^2\left(\frac{\pi(t+\mathrm{i}0^+)}{2L}\right)
	}{
		\sin^2\left(\frac{\pi a}{L}\right)
		-
		\sin^2\left(\frac{\pi(t+\mathrm{i}0^+)}{2L}\right)
	}.
	\label{eq:strip-lorentzian-cross-ratio}
\end{equation}
The arguments of the scaling functions for the two boundary conditions
are \(x_{\mathrm{DD}}=1-r\) and \(x_{\mathrm{NN}}=r\).
The corresponding Lorentzian strip kinematic factor is
\begin{equation}
	Q
	=
	-
	\left(
	\frac{2L}{\pi\epsilon_{\mathrm{uv}}}
	\right)^2
	\frac{
		\sin^2\left(\frac{\pi a}{L}\right)
		\sin^2\left(\frac{\pi(t+\mathrm{i}0^+)}{2L}\right)
	}{
		\sin^2\left(\frac{\pi a}{L}\right)
		-
		\sin^2\left(\frac{\pi(t+\mathrm{i}0^+)}{2L}\right)
	}.
	\label{eq:strip-lorentzian-kinematic-factor}
\end{equation}
Using the result of \cite{Estienne:2023ekf}, the Lorentzian twist-operator two-point function can be written as
\begin{equation}
    \left\langle\sigma_n(a,0)\widetilde{\sigma}_n(a,t)\right\rangle_{\mathrm{strip},\alpha}
	=
	\mathcal C_{n,\alpha}Q^{-\Delta_n}
	\left[
	\prod_{k=1}^{n-1}
	F_{k/n}(x_{\alpha})
	\right]^{-1/2},
	\label{eq:strip-lorentzian-specialized-two-point-twist}
\end{equation}
where \(\alpha=\mathrm{DD}/\mathrm{NN}\) labels the boundary
condition, \(\Delta_n\) and \(F_\nu\) are defined as in Appendix~\ref{app:infinite-line-twist-correlator}, and \(\mathcal C_{n,\alpha}\) is independent of the insertion point and the time separation. Taking the logarithm then gives the corresponding R\'enyi entropy,
\begin{equation}
	S_{n,\alpha}
	=
	c_{n,\alpha}
	+
	\frac{n+1}{12n}\log Q
	+
	\frac{1}{2(n-1)}
	\sum_{k=1}^{n-1}
	\log F_{k/n}(x_{\alpha}),
	\label{eq:strip-lorentzian-renyi}
\end{equation}
where \(c_{n,\alpha}\) is a time-independent normalization constant.
To obtain the short-time behavior of \eqref{eq:strip-lorentzian-renyi} under the NN boundary condition, set \(z=t+\mathrm{i}\delta\), with \(\delta>0\). For fixed \(0<a<L\), the relevant quantities have the small-\(z\) expansions
\begin{equation}
\hspace{2.5em}
\begin{aligned}
Q
&=
-\frac{z^2}{\epsilon_{\mathrm{uv}}^2}
+
O\!\left(
\frac{z^4}{\epsilon_{\mathrm{uv}}^2L^2}
\right),
\\[0.5em]
x_{\mathrm{NN}}
&=
-\frac{\pi^2z^2}
{4L^2\sin^2(\pi a/L)}
+
O\!\left(
\frac{z^4}{L^4}
\right).
\end{aligned}
\end{equation}
Since \(x_{\mathrm{NN}}=O(z^2/L^2)\), the expansion
\(\log F_{\nu}(x)=\nu(1-\nu)x+O(x^2)\) shows that the hypergeometric
contribution is \(O(z^2/L^2)\) and is therefore subleading.
At fixed \(t>0\), the limit \(\delta\to0^+\) sends
\(-z^2=\delta^2-t^2-2\mathrm{i}t\delta\) to the negative real axis from
below. Continuous branch tracking from the principal value at \(t=0\)
therefore yields
\begin{equation}
    \log\left(-\frac{z^2}{\epsilon_{\mathrm{uv}}^2}\right)
    =
    2\log\frac{t}{\epsilon_{\mathrm{uv}}}
    -
    \mathrm{i}\pi,
\end{equation}
and hence
\begin{equation}
	S_{n,\mathrm{NN}}
	=
	c_{n,\mathrm{NN}}
	+
	\frac{n+1}{6n}
	\log\frac{t}{\epsilon_{\mathrm{uv}}}
	-
	\frac{\mathrm{i}\pi(n+1)}{12n}
	+
	O\!\left(\frac{t^2}{L^2}\right),
	\label{eq:NN-short-time-renyi-leading}
\end{equation}
where the leading logarithmic term is independent of \(a\) and \(L\).

\subsection{Same-Region OPE Limit}
\label{app:nn-same-region-ope-limit}

We now consider the Lorentzian two-point function of same-oriented twist
operators for the noncompact massless real scalar field in the vacuum on
a finite segment with NN boundary condition,
\begin{equation}
	\left\langle
	\sigma_n(a,0)\sigma_n(a,t)
	\right\rangle_{\mathrm{strip},\mathrm{NN}} .
\end{equation}
To our knowledge, no closed-form result is currently available at finite
time. Its short-time behavior in the regime
\(\epsilon_{\mathrm{uv}}\ll t\ll a\) can nevertheless be
analyzed using the operator product expansion (OPE).

Let \(g=(1\,2\,\cdots\,n)\) denote the cyclic replica permutation, with
\(\sigma_n\equiv\sigma_g\). Since the two twist operators have the same
orientation, their monodromies combine into \(g^2\) as the insertion
points approach one another. The relevant composite-twist channel is therefore \(\sigma_g\times\sigma_g\longrightarrow\sigma_{g^2}\)
\cite{Calabrese:2012nk}.
For odd \(n\), \(g^2\) is a single \(n\)-cycle, whereas for even \(n\),
it decomposes into two cycles of length \(n/2\). With \(\Delta_n\)
defined as in Appendix~\ref{app:infinite-line-twist-correlator}, the
corresponding composite-twist dimension is
\(\Delta_{g^2}=\Delta_n=\frac{1}{12}(n-\frac{1}{n})\) for odd \(n\)
and
\(\Delta_{g^2}=2\Delta_{n/2}=\frac{1}{12}(n-\frac{4}{n})\) for even
\(n\).
Assuming that this local fusion channel controls the Lorentzian
short-time limit, the leading OPE is
\begin{equation}
	\begin{aligned}
		&\sigma_g(a,0)\sigma_g(a,t)
		\\
		&\hspace{3.5em}\sim
		C_{gg}^{g^2}
		\left[
		-(t+\mathrm{i}0^+)^2
		\right]^{
			(\Delta_{g^2}-2\Delta_n)/2
		}
		\sigma_{g^2}(a),
	\end{aligned}
	\label{eq:nn-same-region-lorentzian-ope}
\end{equation}
where \(C_{gg}^{g^2}\) is the corresponding OPE coefficient. Taking the
expectation value and then the logarithm gives
\begin{equation}
	S_{n,\mathrm{NN}}(t)
	=
	c_{n,\mathrm{NN}}
	+
	\kappa_n
	\log\frac{t}{\epsilon_{\mathrm{uv}}}
	-
	\frac{\mathrm{i}\pi}{2}\kappa_n
	+
	o(1),
	\label{eq:nn-same-region-renyi-short-time}
\end{equation}
where \(c_{n,\mathrm{NN}}\) is independent of \(t\),
\(\kappa_n=(n+1)/(12n)\) for odd \(n\), and
\(\kappa_n=(n^2+2)/[12n(n-1)]\) for even \(n\).

\section{High-Temperature Limit}
\label{app:high-temperaturelimit}

\subsection{Dirichlet Strip}
\label{app:Dirichlet-Strip}

\subsubsection{Doubling of the Replica Cuts}
\label{app:dd-cuts}

We now evaluate the Lorentzian strip two-point
function in Eq.~\eqref{eq:dd-two-point} in the
high-temperature limit,
\begin{equation}
    \operatorname{tr}(T_{A_0B_t}^{\,n})
    =
    \left\langle
        \sigma_n(a,0)
        \widetilde{\sigma}_n(a,t)
    \right\rangle_{\beta,\mathrm{DD}}^{\mathrm{L}}.
    \label{eq:dd-two-point-2}
\end{equation}
To derive its chiral representation, we first
consider its Euclidean counterpart,
\begin{equation}
    \left\langle
        \sigma_n(a,\tau_1)
        \widetilde{\sigma}_n(a,\tau_2)
    \right\rangle_{\beta,\mathrm{DD}}^{\mathrm{E}}.
    \label{eq:Euclidean-strip-two-point}
\end{equation}
In Euclidean strip coordinates \(\xi=x+\mathrm{i}\tau\),
with \(0\leq x\leq L\) and \(\tau\sim\tau+\beta\),
the replica cuts extend along \([0,a]\) at
\(\tau=\tau_1\) and \([a,L]\) at \(\tau=\tau_2\).
With identical Dirichlet boundary conditions on
all replicas, only the interior endpoints of
the cuts at \(x=a\) carry bulk twist fields.

For the massless real scalar field, we write
\(\phi(\xi,\bar{\xi})=\chi(\xi)+\psi(\bar{\xi})\).
The Dirichlet boundary condition at \(x=0\)
relates the two chiral components through
\(\psi(\bar{\xi})=-\chi(-\bar{\xi})\), so that
\begin{equation}
    \phi(\xi,\bar \xi)=\chi(\xi)-\chi(-\bar \xi).
\end{equation}
The boundary condition at \(x=L\) further gives
\(\chi(L+\mathrm{i}\tau)=\chi(-L+\mathrm{i}\tau)\),
implying that \(\chi\) is periodic with period \(2L\).
The unfolded geometry is therefore a torus with
spatial period \(2L\) and Euclidean time period
\(\beta\).

It remains to determine how the replica cuts
extend onto the doubled torus.
We first choose the replica labels so that
crossing either of the original cuts from below
implements the cyclic permutation
\(g=(1,2,\ldots,n)\).
The sewing condition along cut \(i\) is then
\begin{equation}
    \phi_{g(j)}(x,\tau_i^+)
    =\phi_j(x,\tau_i^-).
    \label{eq:dd-sewing}
\end{equation}
A counterclockwise loop crosses a cut upwards at
its left endpoint and downwards at its right endpoint.
In this convention, the bulk twist fields are
\(\widetilde{\sigma}_n(a,\tau_1)\) and
\(\sigma_n(a,\tau_2)\).
This convention is equivalent to that of
Eq.~\eqref{eq:Euclidean-strip-two-point} under the
common relabeling \(j\mapsto n+1-j\) of all replicas,
which exchanges \(g\) and \(g^{-1}\) on both cuts
without changing the order of the insertions.
We use the convention of Eq.~\eqref{eq:dd-sewing}
in what follows.

To determine the sewing conditions on the
reflected cuts, we use the odd extension of the
field imposed by the Dirichlet boundary conditions:
\(\phi'_j(-x,\tau)=-\phi_j(x,\tau)\) and
\(\phi'_j(2L-x,\tau)=-\phi_j(x,\tau)\),
where \(\phi'_j\) denotes the reflected field.
Equation~\eqref{eq:dd-sewing} then gives
\begin{widetext}
\begin{equation}
    \begin{aligned}
        \phi'_{g(j)}(-x,\tau_1^+)
        &=-\phi_{g(j)}(x,\tau_1^+)
        =-\phi_j(x,\tau_1^-)
        =\phi'_j(-x,\tau_1^-),\\
        \phi'_{g(j)}(2L-x,\tau_2^+)
        &=-\phi_{g(j)}(x,\tau_2^+)
        =-\phi_j(x,\tau_2^-)
        =\phi'_j(2L-x,\tau_2^-).
    \end{aligned}
    \label{eq:dd-reflected-cut}
\end{equation}
\end{widetext}
The original and reflected cuts therefore carry
the same permutation \(g\) and join to form
the unfolded cuts \([-a,a]\) and \([a,2L-a]\).
Under reflection, a counterclockwise loop around
an endpoint becomes a clockwise loop around its
image, so the two points carry inverse monodromies.
The left and right endpoints of each unfolded cut
thus carry the chiral twist fields \(\sigma_g\)
and \(\sigma_{g^{-1}}\), respectively.
With this assignment, the Euclidean strip
two-point function in
Eq.~\eqref{eq:Euclidean-strip-two-point}
is represented by the chiral four-point function
\begin{equation}
    \left\langle
        \sigma_g(\xi_1)
        \sigma_{g^{-1}}(\xi_3)
        \sigma_g(\xi_2)
        \sigma_{g^{-1}}(\xi_4)
    \right\rangle_{\mathrm{torus}}^{\mathrm{E}},
\end{equation}
where \(\xi_1=-a+\mathrm{i}\tau_1\),
\(\xi_2=a+\mathrm{i}\tau_2\),
\(\xi_3=a+\mathrm{i}\tau_1\), and
\(\xi_4=2L-a+\mathrm{i}\tau_2\).
To return to the Lorentzian correlator, we shift
all insertion coordinates by \(-\mathrm{i}\tau_1\)
and implement the same Schwinger--Keldysh
continuation as in
Appendix~\ref{app:infinite-line-twist-correlator},
\(\mathrm{i}(\tau_2-\tau_1)\to-t-\mathrm{i}0^+\).
The Lorentzian strip two-point function in
Eq.~\eqref{eq:dd-two-point-2} is thus proportional to
the chiral four-point function
\begin{equation}
    \left\langle
        \sigma_g(z_1)
        \sigma_{g^{-1}}(z_3)
        \sigma_g(z_2)
        \sigma_{g^{-1}}(z_4)
    \right\rangle_{\mathrm{torus}}^{\mathrm{L}},
    \label{eq:chiral-four-point}
\end{equation}
where \(z_1=-a\), \(z_2=a-t-\mathrm{i}0^+\),
\(z_3=a\), and \(z_4=2L-a-t-\mathrm{i}0^+\).
The global sewing conditions on the doubled torus
are fixed by the original Dirichlet theory.

\subsubsection{High-Temperature Expansion}
\label{app:dd-ope}

Having obtained the chiral representation in
Eq.~\eqref{eq:chiral-four-point}, we now evaluate
the four-point function in the high-temperature
limit \(\beta/L\ll1\).
We assume \(0<a<L/2\) and restrict our attention
to one period, \(0<t<2L\).
For this purpose, it is convenient to work in
the spatial propagation channel, in which states
on the thermal circle of circumference \(\beta\)
propagate along the spatial direction.
After the Lorentzian continuation, the projections
of the two unfolded replica cuts onto the spatial
circle are \([-a,a]\) and \([a-t,2L-a-t]\),
with all coordinates understood modulo \(2L\).
Since both cuts carry the same permutation \(g\),
the replica permutation around the thermal circle
is the identity, \(g\), or \(g^2\), depending on
whether the spatial coordinate lies outside both
cuts, within only one cut, or within their overlap.
The lengths of the two cuts add up to the
circumference of the spatial circle.
Consequently, the overlap and the region outside
both cuts have the same length,
\begin{equation}
    \ell_{\mathrm{DD}}(t)=\min\{t,2a,2L-t\}.
    \label{eq:DD-overlap-length}
\end{equation}

To express the torus correlator in terms of
cylinder propagation, we cut the torus along
a thermal cycle through the midpoint of the
region outside both replica cuts.
Since this cycle crosses neither cut, the states
at both ends of the resulting cylinder belong to
the untwisted sector, with a propagation length
\(\ell_{\mathrm{DD}}(t)/2\) at each end.
The cylinder Hamiltonian in this channel is
\begin{equation}
    H_{\rm cyl}
    =
    \frac{2\pi}{\beta}
    \left(L_0-\frac{nc}{24}\right),
\end{equation}
where \(c=1\) for the real scalar field and \(L_0\)
is the Virasoro zero mode of the replicated theory.
The common Casimir contribution cancels against
the leading thermal normalization, so that the
propagation of a state of conformal weight \(h\)
over a distance \(d\) gives a factor
\(\exp(-2\pi dh/\beta)\).
For a discrete spectrum with a gap above the vacuum,
the condition \(\beta\ll\ell_{\mathrm{DD}}(t)\)
therefore suppresses the contributions of excited
states at both ends of the cylinder.
Retaining the identity contribution then reduces
the torus correlator to a vacuum correlator on an
infinitely long thermal cylinder.
For the noncompact free boson, however, the continuous
momentum spectrum extends down to the lowest
conformal weight \cite{Chen:2014hta}.
In the following, we retain only the lowest conformal
weight contributions in both the propagation and
OPE channels, neglecting possible corrections from
the continuous spectrum.

Within this approximation, the cylinder correlator
can be evaluated by mapping the cylinder to the
complex plane through \(w=e^{2\pi z/\beta}\).
The twist insertions are then located at
\(w_j=e^{2\pi z_j/\beta}\).
To identify the relevant OPE channel, we note that
the insertion coordinates given below
Eq.~\eqref{eq:chiral-four-point} satisfy
\begin{equation}
    \min_{\substack{i=1,2\\j=3,4}}
    \operatorname{Re}(z_j-z_i)
    =
    \ell_{\mathrm{DD}}(t).
\end{equation}
It follows that, for \(i=1,2\) and \(j=3,4\),
\begin{equation}
    \left|w_i/w_j\right|
    =
    e^{-2\pi\operatorname{Re}(z_j-z_i)/\beta}
    \leq
    e^{-2\pi\ell_{\mathrm{DD}}(t)/\beta}.
\end{equation}
For \(\beta\ll\ell_{\mathrm{DD}}(t)\), the two
\(\sigma_g\) insertions therefore lie much closer
to the origin than either \(\sigma_{g^{-1}}\)
insertion.
Their separation is thus small compared with
their distances to the other insertions, allowing
us to perform the OPE of the two \(\sigma_g\) fields.
A contour enclosing both \(\sigma_g\) insertions
induces the permutation \(g^2\).
The lowest conformal weight contribution to their
OPE therefore comes from the composite twist field
\(\sigma_{g^2}\) \cite{Calabrese:2012nk}.
The conformal weights of these chiral twist fields
are half of the corresponding bulk scaling dimensions:
\(h_g=\frac{1}{24}(n-\frac{1}{n})\), while
\(h_{g^2}=\frac{1}{24}(n-\frac{1}{n})\) for odd \(n\)
and \(h_{g^2}=\frac{1}{24}(n-\frac{4}{n})\) for even \(n\).
The even--odd distinction arises because \(g^2\)
consists of a single cycle of length \(n\) for odd \(n\)
and two cycles of length \(n/2\) for even \(n\).

As in Eq.~\eqref{eq:nn-same-region-lorentzian-ope},
we retain only the lowest conformal weight contribution
and obtain the chiral OPE
\begin{equation}
    \sigma_g(w_1)\sigma_g(w_2)
    \sim
    C_{gg}^{g^2}
    (w_1-w_2)^{-\alpha_n}
    \sigma_{g^2}(w_2),
    \label{eq:dd-composite-twist-OPE}
\end{equation}
where \(C_{gg}^{g^2}\) is the OPE coefficient and
\(\alpha_n:=2h_g-h_{g^2}\).
Applying this OPE to the plane counterpart of
Eq.~\eqref{eq:chiral-four-point} reduces the
four-point function to a three-point function
involving the composite twist field.
Its coordinate dependence is fixed by global
conformal invariance:
\begin{align}
    &\left\langle
        \sigma_{g^2}(w_2)
        \sigma_{g^{-1}}(w_3)
        \sigma_{g^{-1}}(w_4)
    \right\rangle_{\mathbb C}
    \notag\\
    &\hspace{6.5em}\propto
    \frac{
        (w_4-w_3)^{-\alpha_n}
    }{
        (w_3-w_2)^{h_{g^2}}
        (w_4-w_2)^{h_{g^2}}
    }.
    \label{eq:dd-plane-three-point}
\end{align}
Since \(\lvert w_2/w_j\rvert\ll1\) for \(j=3,4\),
we may approximate \(w_j-w_2\) by \(w_j\) in the
denominator.
To recover the cylinder correlator, we include
the Jacobian factors of the conformal transformation.
Since all four original twist fields have conformal
weight \(h_g\), their Jacobian factors combine into
\[
    \prod_{j=1}^{4}
    \left(\frac{\mathrm dw_j}{\mathrm dz_j}\right)^{h_g}
    =
    \left(\frac{2\pi}{\beta}\right)^{4h_g}
    (w_1w_2w_3w_4)^{h_g}.
\]
Combining these factors with
Eqs.~\eqref{eq:dd-composite-twist-OPE} and
\eqref{eq:dd-plane-three-point}, we obtain,
up to a time-independent normalization factor
that may depend on \(n\),
\begin{equation}
    \operatorname{tr}(T_{A_0B_t}^{\,n})
    \simeq
    \frac{
        (w_1w_2)^{h_g}
        (w_3w_4)^{h_g-h_{g^2}}
    }{
        (w_1-w_2)^{\alpha_n}
        (w_4-w_3)^{\alpha_n}
    }.
    \label{eq:dd-plane-moment}
\end{equation}
To express this result in terms of the cylinder
coordinates, we use the identity
\begin{equation}
    w_i-w_j
    =
    e^{\pi(z_i+z_j)/\beta}
    2\sinh\frac{\pi(z_i-z_j)}{\beta}.
\end{equation}
Using \(2h_g-\alpha_n=h_{g^2}\), the exponential
factors in Eq.~\eqref{eq:dd-plane-moment} combine into
\begin{equation}
    \left(\frac{w_1w_2}{w_3w_4}\right)^{h_{g^2}/2}
    =
    e^{-2\pi Lh_{g^2}/\beta},
\end{equation}
where we have used
\(z_1+z_2-z_3-z_4=-2L\).
Substituting \(z_1-z_2=t-2a+\mathrm{i}0^+\) and
\(z_4-z_3=2L-2a-t-\mathrm{i}0^+\) into the two
hyperbolic sines, we arrive at
\begin{widetext}
\begin{equation}
    \operatorname{tr}(T_{A_0B_t}^{\,n})
    \simeq
    e^{-2\pi Lh_{g^2}/\beta}
    \left[
        2\sinh\frac{\pi(t-2a+\mathrm{i}0^+)}{\beta}
    \right]^{-\alpha_n}
    \left[
        2\sinh\frac{\pi(2L-2a-t-\mathrm{i}0^+)}{\beta}
    \right]^{-\alpha_n}.
    \label{eq:high-temperature-moment}
\end{equation}
\end{widetext}

To obtain the R\'enyi entropy,
we choose the logarithmic branch to be real in
the interval \(2a<t<2L-2a\), where the replica
moment is positive for Gaussian states
\cite{Wang:2026hxj}.
Taking the logarithms of the two hyperbolic-sine
factors in Eq.~\eqref{eq:high-temperature-moment}
separately, we use the asymptotic relation
\begin{equation}
    \log\left[
        2\sinh\frac{\pi(x\pm\mathrm{i}0^+)}{\beta}
    \right]
    \simeq
    \frac{\pi\lvert x\rvert}{\beta}
    \pm\mathrm{i}\pi\Theta(-x),
    \label{eq:dd-log-sinh}
\end{equation}
valid for \(\lvert x\rvert\gg\beta\), where
\(\Theta\) denotes the Heaviside step function.
Using the definition of the R\'enyi entropy and
the identity \(\lvert t-2a\rvert+\lvert 2L-2a-t\rvert
=2[L-\ell_{\mathrm{DD}}(t)]\), we obtain the real
part, up to a time-independent additive term
that may depend on \(n\),
\begin{equation}
    \operatorname{Re}S_n
    \simeq
    \frac{2\pi}{(n-1)\beta}
    \left[
        Lh_{g^2}
        +\alpha_n\bigl(L-\ell_{\mathrm{DD}}(t)\bigr)
    \right].
    \label{eq:dd-high-T-real-general}
\end{equation}
The imaginary part is given by
\begin{equation}
    \operatorname{Im}S_n
    \simeq
    \frac{\pi\alpha_n}{n-1}
    \begin{cases}
        1, & 0<t<2a,\\
        0, & 2a<t<2L-2a,\\
        -1, & 2L-2a<t<2L.
    \end{cases}
    \label{eq:dd-high-T-imag-general}
\end{equation}
The above expressions apply for
\(\beta\ll\ell_{\mathrm{DD}}(t)\) and
\(\lvert t-2a\rvert,\lvert 2L-2a-t\rvert\gg\beta\).
Substituting the conformal weights for odd and even
\(n\) yields Eqs.~\eqref{eq:DD-high-temperature-renyi}
and \eqref{eq:DD-high-temperature-imaginary-renyi}
in the main text.
The same conformal exponent \(\alpha_n\) governs
both the slopes of the real part and the nonzero
plateau values of the imaginary part.
Its even--odd dependence originates from the
conformal weight of the composite twist field.
The replica moment and R\'enyi entropies have period \(2L\).

\subsection{Periodic Circle}
\label{app:pbc-high-temperature}

We now evaluate the Lorentzian four-point function
in Eq.~\eqref{eq:pbc-four-point} in the
high-temperature limit,
\begin{equation}
    \operatorname{tr}(T_{A_0B_t}^{\,n})
    =
    \left\langle
        \sigma_n(0,0)
        \widetilde{\sigma}_n(a,0)
        \sigma_n(a,t)
        \widetilde{\sigma}_n(L,t)
    \right\rangle_{\beta,\mathrm{PBC}}^{\mathrm{L}}.
\end{equation}
We again assume \(0<a<L/2\).
Unlike the Dirichlet case, no doubling is needed.
To determine the replica cuts in the two chiral
sectors, we first consider the Euclidean counterpart,
\begin{equation}
    \left\langle
        \sigma_n(0,\tau_1)
        \widetilde{\sigma}_n(a,\tau_1)
        \sigma_n(a,\tau_2)
        \widetilde{\sigma}_n(L,\tau_2)
    \right\rangle_{\beta,\mathrm{PBC}}^{\mathrm{E}},
\end{equation}
defined on a torus with spatial period \(L\)
and Euclidean time period \(\beta\).
The replica cuts extend along the complementary
arcs \([0,a]\) at \(\tau=\tau_1\) and \([a,L]\)
at \(\tau=\tau_2\).

To compare the two chiral sectors, we introduce
the coordinates \(u=x+\mathrm{i}\tau\) and
\(v=a-x+\mathrm{i}\tau\), obtained from the
holomorphic and antiholomorphic coordinates.
The reflection \(x\mapsto a-x\) leaves the arc
\([0,a]\) unchanged and maps \([a,L]\) to
\([a-L,0]\), which is equivalent to \([a,L]\)
modulo \(L\).
Since the reflection exchanges the endpoints
of each cut and reverses their monodromies,
the left and right endpoints in both coordinates
carry \(\sigma_g\) and \(\sigma_{g^{-1}}\),
respectively, in the convention of
Eq.~\eqref{eq:dd-sewing}.
The two chiral sectors thus have the same
replica-cut configuration.
Shifting the coordinates by \(-\mathrm{i}\tau_1\)
and implementing the same Schwinger--Keldysh
continuation as in the Dirichlet case, we obtain
the insertion coordinates \(z_1=0\),
\(z_2=a-t-\mathrm{i}0^+\), \(z_3=a\), and
\(z_4=L-t-\mathrm{i}0^+\) in both chiral sectors.
The chiral four-point function therefore has
the same insertion structure as in
Eq.~\eqref{eq:chiral-four-point}, but with spatial
period \(L\) rather than \(2L\).

As in Appendix~\ref{app:dd-ope}, we work in
the spatial propagation channel.
For \(0<t<L\), the overlap of the two cuts and
the region outside both cuts have the same length,
\begin{equation}
    \ell_{\mathrm{PBC}}(t)=\min\{t,a,L-t\}.
    \label{eq:PBC-overlap-length}
\end{equation}
The replica permutation is \(g^2\) in the overlap
and the identity outside both cuts.
For \(\beta\ll\ell_{\mathrm{PBC}}(t)\), we cut
the torus along a thermal cycle in the untwisted
region and adopt the same lowest conformal weight
approximation as in the Dirichlet case.

Under the conformal transformation
\(w_j=e^{2\pi z_j/\beta}\), the insertion coordinates
again satisfy
\(\lvert w_i/w_j\rvert
\leq e^{-2\pi\ell_{\mathrm{PBC}}(t)/\beta}\)
for \(i=1,2\) and \(j=3,4\).
We can therefore use the OPE in
Eq.~\eqref{eq:dd-composite-twist-OPE},
involving the composite twist field \(\sigma_{g^2}\).
The calculation of the leading contribution
in each chiral sector proceeds as in
Appendix~\ref{app:dd-ope}, with
\(z_1-z_2=t-a+\mathrm{i}0^+\),
\(z_4-z_3=L-a-t-\mathrm{i}0^+\), and
\(z_1+z_2-z_3-z_4=-L\).
Combining the two chiral contributions within
this approximation, we obtain, up to a
time-independent normalization factor that
may depend on \(n\),
\begin{widetext}
\begin{equation}
    \operatorname{tr}(T_{A_0B_t}^{\,n})
    \simeq
    e^{-2\pi Lh_{g^2}/\beta}
    \left[
        2\sinh\frac{\pi(t-a+\mathrm{i}0^+)}{\beta}
    \right]^{-2\alpha_n}
    \left[
        2\sinh\frac{\pi(L-a-t-\mathrm{i}0^+)}{\beta}
    \right]^{-2\alpha_n},
    \label{eq:PBC-high-temperature-moment}
\end{equation}
\end{widetext}
where \(\alpha_n=2h_g-h_{g^2}\), as in the
Dirichlet case.
Since the two chiral contributions have the same
Lorentzian prescriptions, their phases add.

Taking the logarithms of the two hyperbolic-sine
factors separately, as in the Dirichlet case,
and using Eq.~\eqref{eq:dd-log-sinh}, we obtain
the real part, up to a time-independent additive
term that may depend on \(n\),
\begin{equation}
    \operatorname{Re}S_n
    \simeq
    \frac{4\pi}{(n-1)\beta}
    \left[
        Lh_g-\alpha_n\ell_{\mathrm{PBC}}(t)
    \right].
    \label{eq:pbc-high-T-real}
\end{equation}
The imaginary part is given by
\begin{equation}
    \operatorname{Im}S_n
    \simeq
    \frac{2\pi\alpha_n}{n-1}
    \begin{cases}
        1, & 0<t<a,\\
        0, & a<t<L-a,\\
        -1, & L-a<t<L.
    \end{cases}
    \label{eq:pbc-high-T-imag}
\end{equation}
The above expressions apply for
\(\beta\ll\ell_{\mathrm{PBC}}(t)\) and
\(\lvert t-a\rvert,\lvert L-a-t\rvert\gg\beta\).
Substituting the conformal weights yields
Eqs.~\eqref{eq:PBC-high-temperature-renyi}
and \eqref{eq:PBC-high-temperature-imaginary-renyi}
in the main text.

As in the Dirichlet case, we neglect possible
corrections from the continuous momentum spectrum.
The predicted period is \(L\), half that of the
Dirichlet case, while the magnitudes of the
nonzero imaginary plateaus are twice as large.
More generally, within the same approximation
and up to a time-independent additive term in
the real part that may depend on \(n\), the
results for the two boundary conditions are related by
\begin{equation}
    S_n^{\mathrm{PBC}}(t;L,a,\beta)
    \simeq
    2S_n^{\mathrm{DD}}
    \left(t;\frac{L}{2},\frac{a}{2},\beta\right).
    \label{eq:PBC-DD-high-temperature-relation}
\end{equation}

\section{Numerical Implementation}
\label{app:numerical-implementation}

\subsection{Spectrum Computation}
\label{app:von_Neumann_Entropy_numerical}

Direct evaluation of the spectrum involves computing all
\(2d\) roots of \(\mathcal P(z):=\det Q(z)\),
even though only the \(d\) roots inside the unit disk are needed.  Fortunately, owing to the special structure of \(Q(z)\), this is
equivalent to selecting the stable spectrum of the associated
\(T\)-palindromic quadratic eigenvalue problem.  We follow the structure-preserving solvent approach of \cite{GuoLin2010}, which reduces the problem to a nonlinear matrix equation and computes its stabilizing solution using a structure-preserving doubling algorithm.  In practice, 
we initialize \(A_0=X^{T}\), \(Q_0=-E\), and \(P_0=0\), and iterate
\begin{equation}
	\begin{aligned}
		A_{k+1}
		&=
		A_k(Q_k-P_k)^{-1}A_k,\\
		Q_{k+1}
		&=
		Q_k-A_k^T(Q_k-P_k)^{-1}A_k,\\
		P_{k+1}
		&=
		P_k+A_k(Q_k-P_k)^{-1}A_k^T.
	\end{aligned}
\end{equation}
Upon convergence, \(Q_k\) approaches the stabilizing solution \(Y_s\).
The required \(d\) roots are then obtained directly as the eigenvalues 
of \(Y_s^{-1}X^{T}\).

\subsection{Branch Prescriptions}
\label{app:numerical-branch}

The entropies considered above involve complex logarithms whose branches
are not fixed by their definitions alone, while the continuum results
also contain hypergeometric functions with nontrivial branch structure.
We adopt the same branch prescriptions as in \cite{Wang:2026hxj}. For
the complex logarithms appearing in the R\'enyi entropies and the
continuum results, we initialize them on their principal branches at the
first nonsingular point and subsequently track their phases continuously
as the parameter is varied, adding or subtracting integer multiples of
\(2\pi\) whenever required by continuity. By contrast, all logarithms
appearing in the von Neumann entropy are evaluated on their principal
branches. The hypergeometric function
\(F_\nu(x)={}_2F_1(\nu,1-\nu;1;x)\) appearing in the continuum results
has a branch cut along \([1,\infty)\) on its standard principal branch.
We similarly initialize the function on its principal branch and then
follow it continuously along the path traced by its argument.

\bibliography{ref}

\end{document}